\documentclass[aps,prmaterials,reprint,superscriptaddress,amsmath,amssymb,floatfix]{revtex4-2}

\usepackage[T1]{fontenc}
\usepackage{graphicx}
\usepackage{dcolumn}
\usepackage{bm}
\usepackage{booktabs}
\usepackage{xcolor}
\usepackage[colorlinks=true,linkcolor=blue,citecolor=blue,urlcolor=blue]{hyperref}

\begin{document}

\title{A First-Principles-Informed Kinetic and Thermodynamic Framework for Atmospheric-Pressure MOVPE of $\mathrm{In}_x\mathrm{Ga}_{1-x}\mathrm{N}$}

\author{Masataka Imura}
\email{imura.masataka@nims.go.jp}
\affiliation{Research Center for Electronic and Optical Materials, National Institute for Materials Science (NIMS), 1-1, Namiki, Tsukuba, Ibaraki 305-0044, Japan}

\author{Yuichi Ota}
\email{ota.yuichi@pu-toyama.ac.jp}
\affiliation{Intelligent Robotics Engineering, Faculty of Information Engineering, Toyama Prefectural University, 5180 Kurokawa, Imizu, Toyama 939-0398, Japan}

\date{\today}

\begin{abstract}
We present a first-principles-informed kinetic and thermodynamic analysis of atmospheric-pressure ($100\ \mathrm{kPa}$) metal-organic vapor phase epitaxy (MOVPE) of coherent $\mathrm{In}_x\mathrm{Ga}_{1-x}\mathrm{N}$ ($x_{\mathrm{In}} < 0.25$) superlattices, separating ab initio energetics from empirically fitted growth parameters and model hypotheses. First, hybrid-functional thermochemistry and kinetic modeling show that within the tested ideal-gas and bimolecular-sink frameworks, reversible $\mathrm{2\,In \rightleftharpoons In_2}$ dimerization (using both DFT and experimental dissociation energies) or second-order condensation cannot sustain the apparent $78\text{--}90\%$ reduction in relative In incorporation efficiency while preserving flow linearity; however, growth-rate linearity alone cannot separate gas-phase from surface first-order In loss. Re-evaluated standard and partial-pressure thermochemistry confirms that $\mathrm{H_2}$-assisted InN etching is thermodynamically favorable in $\mathrm{H_2}$ carrier gas ($\Delta G \approx -8.3\text{ to }-8.6\ \mathrm{kcal/mol}$) but reverses sign in $\mathrm{N_2}$ ($+5.4\text{ to }+8.6\ \mathrm{kcal/mol}$ at $p_{\mathrm{NH_3}} \approx 0.33\ \mathrm{atm}$). Second, a conditional surface-coverage model distinguishes two opposite flow operations: increasing Ga flow alone at fixed effective In supply gives $0 \le (\partial\ln R_{\mathrm{In}}/\partial\ln f_{\mathrm{Ga}}) < 1$ (lowering $x_{\mathrm{In}}$ unless loss decreases with Ga flow), whereas proportional scaling of all precursors at fixed nominal V/III and vapor-phase In ratios raises $x_{\mathrm{In}}$ by reducing the relative contribution of In desorption. Third, multi-scale DFT and machine-learning interatomic potential calculations with 72-atom harmonic phonons demonstrate strictly convex free energy and zero binodal driving force specifically under uniform coherent clamping on GaN$(0001)$ for $x < 0.25$ at $700\text{--}790\,^\circ\mathrm{C}$, without extrapolating to relaxed or high-In films.
\end{abstract}

\maketitle

\section{Introduction}

The limited thermal stability of InN, associated with the high equilibrium vapor pressure of nitrogen, poses a challenge for metal-organic vapor phase epitaxy (MOVPE) \cite{Bhuiyan2003,Matsuoka2002}. Although single-crystalline wurtzite InN has been grown by MOVPE \cite{Matsuoka2002}, improving its crystalline quality remains difficult \cite{Yamamoto2009}. At low temperatures, inefficient $\mathrm{NH_3}$ decomposition limits the supply of reactive nitrogen, whereas higher temperatures promote thermal degradation of InN \cite{Bhuiyan2003,Yamamoto2009}. Pressurized-reactor MOVPE has been explored as a means of extending the growth-temperature range \cite{Kimura2012}.

During the growth of $\mathrm{In}_x\mathrm{Ga}_{1-x}\mathrm{N}$, the need to preserve InN stability must be reconciled with the higher temperatures favored for GaN growth. Typical MOVPE growth temperatures differ by about $500\,^\circ\mathrm{C}$ between GaN (about $1050\,^\circ\mathrm{C}$ in $\mathrm{H_2}$) and InN (about $500\text{--}600\,^\circ\mathrm{C}$) \cite{Matsuoka2002,Yamamoto2009}. This disparity, together with the approximately $11\%$ lattice mismatch and the wide bulk miscibility gap \cite{Stringfellow1999,Ho1996,Burton2006}, complicates control of alloy composition and crystalline quality.

Low-indium-content $\mathrm{In}_x\mathrm{Ga}_{1-x}\mathrm{N}$ ($x_{\mathrm{In}} < 0.25$) quantum wells and superlattices (SLs) are used in ultraviolet-to-green light-emitting diodes, laser diodes, and intersubband optoelectronic devices \cite{Nakamura2000,Vurgaftman2003}. Reproducible device performance requires precise control of alloy composition and layer thickness. A central question is how indium incorporation in this composition range depends on growth temperature and precursor flow rates.

Imura \textit{et al.} \cite{Imura2026} grew pseudomorphic six-period GaN/$\mathrm{In}_x\mathrm{Ga}_{1-x}\mathrm{N}$ SLs with thin wells ($2\text{--}3\ \mathrm{nm}$, $x_{\mathrm{In}} < 0.25$) to minimize the effects of strain relaxation, phase separation, and mixed 2D/3D growth. They performed atmospheric-pressure MOVPE ($100\ \mathrm{kPa}$) at $700\text{--}790\,^\circ\mathrm{C}$ using triethylgallium (TEGa), trimethylindium (TMIn), and $\mathrm{NH_3}$ in $\mathrm{N_2}$ carrier gas. High-resolution x-ray diffraction dynamical analyses revealed that the effective GaN and InN growth rates inside the alloy decouple into independent linear functions of their respective molar flow rates $f_i$:
\begin{equation}
    \mathrm{GR}_{i\text{-}\mathrm{N}} = f_i \gamma_i(T) - \delta_{i\text{-}\mathrm{N}}(T) \qquad (i = \mathrm{Ga, In}),
    \label{eq:imura}
\end{equation}
Here, $\gamma_i(T)$ denotes the incorporation efficiency (slope), and $\delta_{i\text{-}\mathrm{N}}(T)$ is an effective flow-independent loss term. The intercept is $-\delta_{i\text{-}\mathrm{N}}(T)$. The results of Ref.~\cite{Imura2026} motivate the following four observations and interpretations:
\begin{enumerate}
    \item \textit{Divergent incorporation efficiencies $\gamma_{\mathrm{Ga}}(T)$ vs.\ $\gamma_{\mathrm{In}}(T)$}: Across $700\text{--}790\,^\circ\mathrm{C}$, $\gamma_{\mathrm{Ga}}$ increases slightly ($0.127 \to 0.142\ \mathrm{nm/\mu mol}$), whereas $\gamma_{\mathrm{In}}$ is $5\text{--}10\times$ smaller and drops by nearly half ($0.028 \to 0.014\ \mathrm{nm/\mu mol}$), representing an apparent $78\text{--}90\%$ reduction in relative incorporation efficiency ($\gamma_{\mathrm{In}}/\gamma_{\mathrm{Ga}} = 0.218 \to 0.102$).
    \item \textit{Low apparent desorption barrier of the InN component ($E_a \approx 0.48\text{--}0.49\ \mathrm{eV}$)}: While $\delta_{\mathrm{GaN}}$ remains small ($\approx 0.12\ \mathrm{nm/min}$), the magnitude of the linear-fit intercept $\delta_{\mathrm{InN}}$ increases from $0.277$ ($700\,^\circ\mathrm{C}$) to $0.445\ \mathrm{nm/min}$ ($790\,^\circ\mathrm{C}$), reflecting preferential surface In loss relative to the GaN matrix rather than binary InN sublimation.
    \item \textit{Matrix stabilization of low-$x$ InN}: Binary InN decomposes rapidly at $700\text{--}790\,^\circ\mathrm{C}$, yet the InN component inside coherent $\mathrm{In}_x\mathrm{Ga}_{1-x}\mathrm{N}$ ($x < 0.25$) on GaN$(0001)$ incorporates linearly without measurable dependence on $f_{\mathrm{Ga}}$ within the standard $100\ \mathrm{kPa}$ regime (distinct from reduced-pressure $150\ \mathrm{Torr}$ MOVPE of thicker intermediate-$x$ InGaN films \cite{Yamamoto2013}). Post-growth annealing studies indicate that $\mathrm{In}_x\mathrm{Ga}_{1-x}\mathrm{N}$ films can undergo thermal decomposition, particularly at higher In contents \cite{Thaler2010}.
    \item \textit{Process-window limits}: Eq.~(\ref{eq:imura}) breaks down in the excess-In regime (Series~D, $\mathrm{VR} = f_{\mathrm{In}}/(f_{\mathrm{Ga}}+f_{\mathrm{In}}) \ge 0.704$, where AFM reveals V-pit coalescence and islanding, analogous to AFM-observed growth-mode transitions in InGaN heteroepitaxy \cite{Oliver2005}, though AFM morphology alone is distinct from direct evidence of metallic In droplets) and at low temperature ($T_g = 600\,^\circ\mathrm{C}$, via composition fluctuation and relaxation); in separate $520\ \mathrm{nm}$ MQW growth tests, reducing the nominal V/III ratio to $\approx 1000$ caused discoloration and luminescence quenching \cite{Imura2026}.
\end{enumerate}

Prior studies established thermodynamic vapor--solid composition models \cite{Koukitu1996}, linear component growth-rate addition in MOVPE \cite{Ou1998}, coupled mass-transport and nitrogen/ammonia surface-kinetics simulations \cite{Karpov1999}, reaction-pathway simulations of InGaN MOVPE incorporating atomic In re-evaporation \cite{Ohkawa2019}, empirical studies of In incorporation efficiency versus temperature, $\mathrm{H_2}$, and group-III flows (using TMGa) \cite{Bosi2004}, catalytic $\mathrm{NH_3}$ decomposition to relax low-temperature InN growth limits \cite{Yamamoto2016cat}, and ab initio surface-termination and In-adsorption thermodynamics \cite{Kempisty2023}. Building on those foundations, we compare six kinetic model families using the 23 Series~A--C samples and assess the limits of linear extrapolation using the remaining 11 Series~D samples (34 SL datasets taken from Table~IV of Ref.~\cite{Imura2026}), and evaluate the finite-temperature stability of wurtzite $\mathrm{In}_x\mathrm{Ga}_{1-x}\mathrm{N}$ alloys combining harmonic phonons, a DFT-fine-tuned machine-learning interatomic potential, and a coherent-strain constraint factor $\lambda$; as an additional extension, we also evaluate how clean nonpolar $m$-plane $(1\bar{1}00)$ and $a$-plane $(11\bar{2}0)$ terminations alter adatom binding energetics relative to $c$-plane $(0001)$.

\section{Computational Methodology}

\subsection{Solid-State DFT, Chemical Bonding, and Multi-Scale Alloy Thermodynamics}
All solid-state plane-wave DFT calculations were performed using \textsc{VASP} 6.6.1 \cite{Kresse1996,Blochl1994} with the Perdew--Burke--Ernzerhof (PBE) functional \cite{PBE1996} and projector augmented-wave (PAW) potentials (\texttt{Ga\_d} with $3d^{10}$, \texttt{In\_d} with $4d^{10}$, \texttt{N}, \texttt{H}, and fractional-charge pseudohydrogen with $0.75\,e$). Bulk cohesive energies $E_{\mathrm{coh}}$ (GaN, InN, coherently strained InN/GaN, and body-centered tetragonal metallic In) and spin-polarized atomic references ($15\ \text{\AA}$ cubic boxes) used a $500\ \mathrm{eV}$ plane-wave cutoff and $8\times 8\times 5$ ($12\times 12\times 8$ for metallic In) $\Gamma$-centered $k$-meshes. Chemical bonding was partitioned into covalent orbital overlap ($-\mathrm{ICOHP}$) and ionic Madelung electrostatics ($E_{\mathrm{Mad}}$) via \textsc{LOBSTER} 6.0.0 \cite{Maintz2016,Nelson2020} (charge spilling $<0.91\%$). Real-space atomic charges were computed via Bader partitioning \cite{Henkelman2006} including core-charge augmentation.

Random $\mathrm{In}_x\mathrm{Ga}_{1-x}\mathrm{N}$ alloys ($x = 0.25, 0.50, 0.75$) were constructed as 32-atom ($2\times 2\times 2$) and 72-atom ($3\times 3\times 2$) wurtzite special quasirandom structures (SQS) \cite{Zunger1990} using \textsc{icet} 4.0 \cite{Angqvist2019} (four pair and four triplet cluster orbits, cutoffs $5.8$ and $4.2\ \text{\AA}$), fully relaxed and evaluated statically at $500\ \mathrm{eV}$ ($2\times 2\times 2$ $k$-mesh). To access 256- and 512-atom random supercells across the dilute composition range ($x = 0.0625\text{--}0.75$) and compute harmonic phonons with \textsc{Phonopy} \cite{Togo2023}, we fine-tuned the \textsc{MACE-MPA-0} foundation interatomic potential \cite{Batatia2022,Batatia2024} on 89 DFT relaxation frames (validation RMSE $2.5\ \mathrm{meV/atom}$ and $3.5\,\mathrm{meV}/\text{\AA}$; direct same-coordinate 72-atom SQS error $-0.69$ to $-2.78\ \mathrm{meV/f.u.}$, Sec.~VII). Harmonic force constants were evaluated in double precision after relaxing forces below $10^{-5}\,\mathrm{eV}/\text{\AA}$ using $5\times 5\times 3$ (300-atom) binary supercells and 72-atom SQS cells (432 displacements per composition).

Surface adsorption at the $\mathrm{T4}$ site, surface In substitution, the candidate $\mathrm{GaN(0001)\text{-}3H(T1)}$ reconstruction, and nonpolar cleavage energies were calculated using 32-atom GaN slabs ($\ge 14\ \text{\AA}$ vacuum, $450\ \mathrm{eV}$ cutoff, $2\times 2\times 1$ $k$-mesh, bottom two bilayers fixed, force tolerance $0.02\,\mathrm{eV}/\text{\AA}$): polar Ga-terminated $(0001)$ with electron-counting-rule (ECR) $0.75\,e$ pseudohydrogen bottom-N passivation \cite{Kangawa2026} and dipole correction, nonpolar $m$-plane $(1\bar{1}00)$ ($2\times 1$, 4 bilayers), and nonpolar $a$-plane $(11\bar{2}0)$ ($1\times 1$, 8 atomic planes).

\subsection{Gas-Phase Quantum Chemistry and Kinetic Modeling}
Gas-phase diatomic bond dissociation energies $D_e$ (PBE0-D4/def2-TZVP) and stepwise pyrolysis pathways of TEGa, TMIn, trimethylgallium (TMGa), $\mathrm{NH_3}$, and $\mathrm{C_1\text{--}C_2}$ hydrocarbons were computed with \textsc{ORCA} 6.1.1 \cite{Neese2020,Adamo1999,Caldeira2019,Weigend2005}. Molecular geometries and analytical Hessian thermal corrections were obtained at PBE0-D4/def2-SVP (def2-ECP for In), followed by single-point electronic energy refinement at PBE0-D4/def2-TZVPP to suppress basis-set superposition error. Partition functions and NASA polynomials ($10\text{--}3000\ \mathrm{K}$) were generated via \textsc{Arkane} \cite{Dana2023} (\textsc{RMG-Py} 4.0.0 \cite{Gao2016}) to evaluate gas-phase reaction thermochemistry and inform the empirical kinetic analysis. For condensed-phase $\mathrm{H_2}$-assisted InN etching ($\mathrm{InN(s) + \frac{3}{2}H_2(g) \to In(l) + NH_3(g)}$), we used NIST-JANAF data ($P^\circ = 1\ \mathrm{bar}$) for $\mathrm{H_2(g)}$ and $\mathrm{NH_3(g)}$ \cite{Chase1998}, self-consistent SGTE Gibbs-energy functions for solid and liquid In ($S^\circ_{298} = 57.650\ \mathrm{J/(mol\cdot K)}$, $T_m = 429.75\ \mathrm{K}$, $\Delta H_{\mathrm{fus}} = 3.281\ \mathrm{kJ/mol}$, $\Delta S_{\mathrm{fus}} = 7.635\ \mathrm{J/(mol\cdot K)}$) \cite{Dinsdale1991}, calorimetric $\Delta_f H^\circ_{298}(\mathrm{InN}) = -28.6 \pm 9.2\ \mathrm{kJ/mol}$ \cite{Ranade2001}, and the standard entropy ($S^\circ_{298} = 42.51\ \mathrm{J/(mol\cdot K)}$) and heat-capacity polynomial $C_p(T)$ of solid InN from Leitner \textit{et al.} \cite{Leitner2004} (experimental $C_p$ $305\text{--}390\ \mathrm{K}$ and enthalpy $427\text{--}774\ \mathrm{K}$, extrapolated to $1063.15\ \mathrm{K}$), with an entropy sensitivity check using $S^\circ_{298} = 31.6 \pm 3\ \mathrm{J/(mol\cdot K)}$ from Onderka \textit{et al.} \cite{Onderka2002}. JANAF gas-phase values at $1\ \mathrm{bar}$ were converted to the $P^\circ = 1\ \mathrm{atm}$ standard state of Table~\ref{tab:stepwise} via $\Delta G^\circ(1\ \mathrm{atm}) = \Delta G^\circ(1\ \mathrm{bar}) + \Delta\nu_{\mathrm{gas}} RT\ln(1.01325)$ ($\Delta\nu_{\mathrm{gas}} = -0.5$; shift $-0.013$ to $-0.014\ \mathrm{kcal/mol}$). The quoted uncertainty of $\pm 2.20\ \mathrm{kcal/mol}$ reflects only the uncertainty in the calorimetric enthalpy of formation of InN \cite{Ranade2001} and excludes extrapolation uncertainty and inter-study spread in $S^\circ_{298}(\mathrm{InN})$. The complete 34-sample dataset, model equations, fitted parameter tables, and auxiliary benchmarks are provided in the Supplemental Material; raw DFT/ORCA/MLIP input files and scripts are available upon reasonable request.

\section{Bulk Bonding Disparity and Coherent Compressive Strain}

\begin{table}[b]
\scriptsize
\setlength{\tabcolsep}{2.2pt}
\caption{\label{tab:bulk_strain}Bulk and $(0001)$-coherently strained bonding metrics for wurtzite GaN and InN from DFT, COHP, Bader charge, and hybrid-functional diatomic calculations.}
\begin{ruledtabular}
\begin{tabular}{lcccc}
Property & GaN & InN & InN/GaN & Shift \\
\hline
$E_{\mathrm{coh}}$ (eV/f.u.) & $8.808$ & $7.371$ & $6.786$ & $-0.585$ \\
Axial $d_\parallel$ (\AA) & $1.976$ & $2.193$ & $2.118$ & $-0.075$ \\
Basal $d_\perp$ (\AA) & $1.967$ & $2.185$ & $2.102$ & $-0.083$ \\
Axial $-\mathrm{ICOHP}$ (eV) & $4.98$ & $3.97$ & $4.42$ & $+0.45$ \\
$E_{\mathrm{Mad}}$ (eV/f.u.) & $-11.59$ & $-10.32$ & $-11.40$ & $-1.08$ \\
Bader $q_{\mathrm{III}}$ ($e$) & $+1.537$ & $+1.427$ & $+1.422$ & $-0.005$ \\
Diatomic $D_e$ (eV) & $2.184$ & $1.703$ & \dots & $0.481$ \\
\end{tabular}
\end{ruledtabular}
\end{table}

\begin{figure}[t]
\centering
\includegraphics[width=\columnwidth]{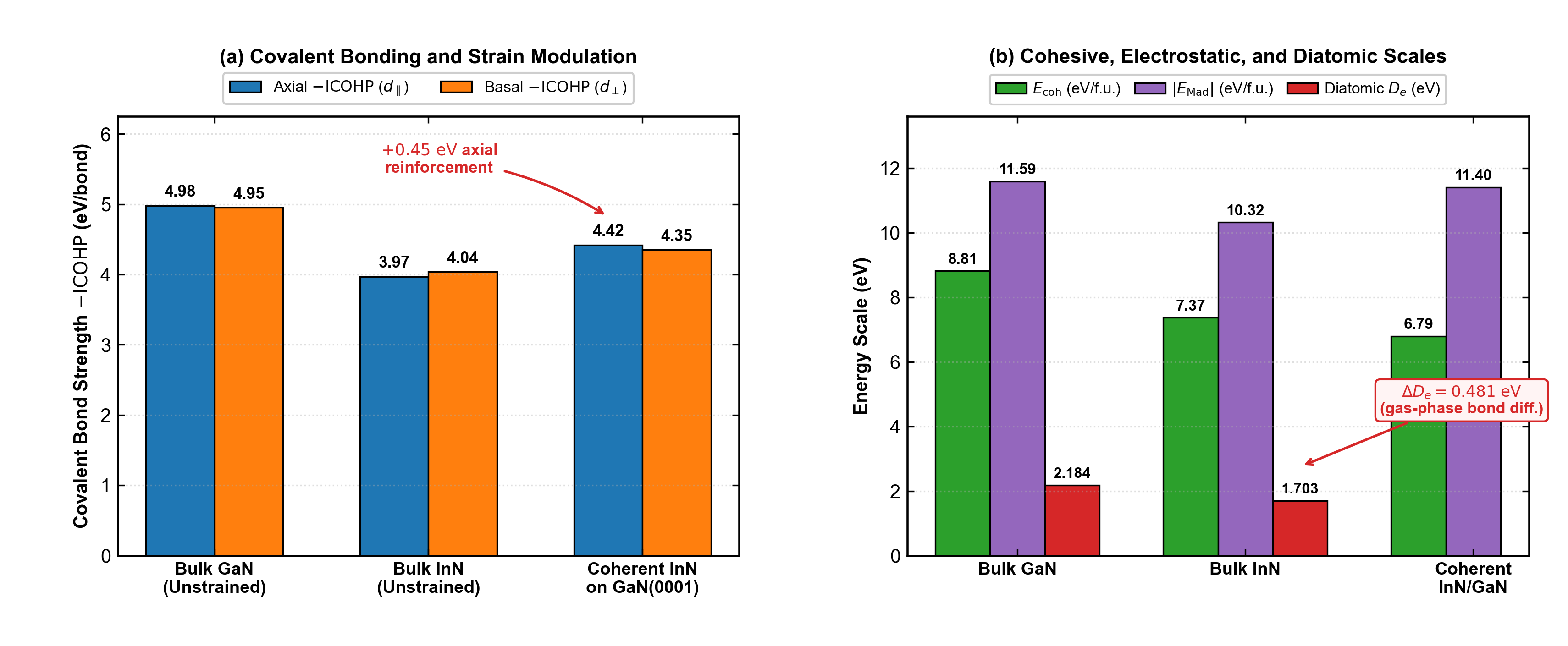}
\caption{\label{fig:fig1}Electronic-structure origin of GaN/InN bonding disparity and coherent strain modulation on GaN$(0001)$. (a) Covalent bond strength ($-\mathrm{ICOHP}$) showing $+0.45\ \mathrm{eV}$ axial electronic bond reinforcement under coherent biaxial compression. (b) Cohesive energy $E_{\mathrm{coh}}$, ionic Madelung energy $|E_{\mathrm{Mad}}|$, and gas-phase diatomic dissociation energy $D_e$; the differential $\Delta D_e = 0.481\ \mathrm{eV}$ is comparable in magnitude to, though not a directly computed transition-state barrier for, the empirical apparent desorption energy $E_a^{\mathrm{exp}} = 0.477\ \mathrm{eV}$ \cite{Imura2026}.}
\end{figure}

Table~\ref{tab:bulk_strain} and Fig.~\ref{fig:fig1} establish the bonding hierarchy governing $\mathrm{In}_x\mathrm{Ga}_{1-x}\mathrm{N}$ epitaxy. Relative to wurtzite GaN ($E_{\mathrm{coh}} = 8.808\ \mathrm{eV/f.u.}$), wurtzite InN ($7.371\ \mathrm{eV/f.u.}$) exhibits a \textit{dual bonding vulnerability}: both its covalent orbital overlap ($-\mathrm{ICOHP} = 3.97$ vs.\ $4.98\ \mathrm{eV}$) and its ionic Madelung cohesion ($-10.32$ vs.\ $-11.59\ \mathrm{eV/f.u.}$, reinforced by lower Bader ionization $+1.427\,e$ vs.\ $+1.537\,e$) are substantially weaker. At the single-bond molecular scale, the hybrid-functional diatomic dissociation energies are $D_e(\mathrm{Ga\text{-}N}) = 2.184\ \mathrm{eV}$ and $D_e(\mathrm{In\text{-}N}) = 1.703\ \mathrm{eV}$, yielding a differential bond strength of
\begin{equation}
    \Delta D_e(\mathrm{Ga\text{-}N} - \mathrm{In\text{-}N}) = 0.481\ \mathrm{eV},
\end{equation}
which is comparable in magnitude to the empirical apparent activation energy for desorption of the InN component from the growing $\mathrm{In}_x\mathrm{Ga}_{1-x}\mathrm{N}$ surface on GaN$(0001)$ ($E_a^{\mathrm{exp}} = 0.477\ \mathrm{eV}$, reported $\approx 0.49\ \mathrm{eV}$ \cite{Imura2026}; statistical uncertainty and $E_a$ profile sensitivity are analyzed in Sec.~V). We emphasize that $\Delta D_e = 0.481\ \mathrm{eV}$ (gas-phase diatomic bond difference), $E_{\mathrm{ads}}(\mathrm{In}) - E_{\mathrm{ads}}(\mathrm{Ga}) = +0.485\ \mathrm{eV}$ (bare-surface adsorption difference), and $|E_{\mathrm{ads}}^{\mathrm{3H(T1)}}| = 1.506\ \mathrm{eV}$ are distinct thermodynamic energy scales rather than directly computed desorption transition-state barriers; with a constant prefactor, a $1.506\ \mathrm{eV}$ barrier would increase $4.57\times$ across $700\text{--}790\,^\circ\mathrm{C}$ versus the experimental intercept ratio $0.445/0.277 \approx 1.61\times$. Note that binary InN itself decomposes and desorbs far more rapidly at $700\text{--}790\,^\circ\mathrm{C}$; here, bulk and coherently strained InN serve strictly as end-member bonding references for local In--N units embedded in the GaN-rich alloy matrix.

When InN is coherently compressed onto the DFT-relaxed GaN$(0001)$ lattice ($a = 3.2184\ \text{\AA}$, $c = 6.20\ \text{\AA}$; distinct from the MLIP equilibrium $a_{\mathrm{GaN}} = 3.2139\ \text{\AA}$ used in the multi-scale alloy calculations of Sec.~VII), internal tetrahedral relaxation contracts both axial ($2.193 \to 2.118\ \text{\AA}$, $+3.5\%$ in $1/d_\parallel$) and basal ($2.185 \to 2.102\ \text{\AA}$) bonds. This increases axial $-\mathrm{ICOHP}$ by $+0.45\ \mathrm{eV/bond}$ and deepens the full Ewald Madelung energy by $-1.08\ \mathrm{eV/f.u.}$ ($+10.5\%$, reflecting collective sensitivity of the lattice sum to the $c/a$ ratio and internal parameter $u$ as well as bond contraction at nearly invariant Bader charge $q_{\mathrm{In}} = +1.422\,e$). This reconciles local bond reinforcement with the macroscopic \textit{compositional pulling effect} \cite{Hiramatsu1997,Pereira2002,Stringfellow2010}: while positive elastic strain energy $\Delta E_{\mathrm{strain}}(x) > 0$ raises the solid In chemical potential ($\partial \Delta E_{\mathrm{strain}}/\partial x > 0$) and limits the equilibrium In fraction, uniform coherent compression thermodynamically suppresses phase separation via $\partial^2 \Delta E_{\mathrm{strain}}/\partial x^2 > 0$ (Sec.~VII).

\section{Stepwise Gas-Phase Pyrolysis at 100 kPa}

\begin{table*}[t]
\scriptsize
\setlength{\tabcolsep}{2.6pt}
\caption{\label{tab:stepwise}Stepwise gas-phase pyrolysis, dimerization, hydrocarbon (ORCA PBE0-D4/def2-TZVPP//def2-SVP), and condensed-phase $\mathrm{H_2}$-etching thermochemistry at standard state $P^\circ = 1\ \mathrm{atm}$ ($\Delta H^\circ_{298}, \Delta G^\circ$ in $\mathrm{kcal/mol}$; $\Delta S^\circ_{298}$ in $\mathrm{cal/(mol\cdot K)}$) evaluated via constant $\Delta H^\circ_{298}, \Delta S^\circ_{298}$ for gas reactions across $700\text{--}790\,^\circ\mathrm{C}$. Exact RRHO $\Delta C_p$ corrections for TEGa Step~2 shift $\Delta G^\circ$ by $+1.78$ ($700\,^\circ\mathrm{C}$) and $+2.22\ \mathrm{kcal/mol}$ ($790\,^\circ\mathrm{C}$). The $\mathrm{H_2}$-etching row lists $\Delta H^\circ_{298}$ and $\Delta S^\circ_{298}$ relative to solid $\mathrm{In(s)}$ using the primary-source thermodynamic data detailed in Sec.~II.B (converted to $P^\circ = 1\ \mathrm{atm}$), whereas $\Delta G^\circ_{700}$ and $\Delta G^\circ_{790}$ explicitly include In fusion ($\Delta H_{\mathrm{fus}} = 3.281\ \mathrm{kJ/mol}$ to $\mathrm{In(l)}$) and $C_p(T)$ integration ($\pm 2.20\ \mathrm{kcal/mol}$ from $\Delta_f H^\circ_{298}(\mathrm{InN})$ uncertainty alone; complete polynomials and $S^\circ_{298}(\mathrm{InN})$ sensitivity in Supplemental Table~S3).}
\begin{ruledtabular}
\begin{tabular}{llccccc}
Step & Elementary Process & $\Delta H^\circ_{298}$ & $\Delta S^\circ_{298}$ & $\Delta G^\circ_{700}$ & $\Delta G^\circ_{790}$ & Role in $100\ \mathrm{kPa}$ MOVPE \\
\hline
TEGa 1 & $\mathrm{Ga(C_2H_5)_3 \to GaH(C_2H_5)_2 + C_2H_4}$ & $+29.57$ & $+36.79$ & $-6.23$ & $-9.54$ & Spontaneous $\beta$-elimination \\
TEGa 2 & $\mathrm{GaH(C_2H_5)_2 \to GaH_2(C_2H_5) + C_2H_4}$ & $+30.45$ & $+31.34$ & $-0.05$ & $-2.87$ & Exergonic under real $Q$ (not $\gamma_{\mathrm{Ga}}$ driver) \\
TEGa 3 & $\mathrm{GaH_2(C_2H_5) \to GaH_3 + C_2H_4}$ & $+30.01$ & $+32.95$ & $-2.06$ & $-5.02$ & Volatile $\mathrm{GaH_3}$ monomer \\
TEGa Net & $\mathrm{Ga(C_2H_5)_3 \to GaH_3 + 3\,C_2H_4}$ & $+90.02$ & $+101.07$ & $-8.34$ & $-17.43$ & Favorable volatile $\mathrm{GaH_3}$ formation \\
$\mathrm{GaH_3}$ Dec. & $\mathrm{GaH_3 \to Ga(g) + \frac{3}{2}H_2}$ & $+35.75$ & $+34.67$ & $+2.01$ & $-1.11$ & Suppressed vs.\ $\mathrm{GaH_3}$ transport \\
\addlinespace
TMIn 1 & $\mathrm{In(CH_3)_3 \to In(CH_3)_2^\bullet + CH_3^\bullet}$ & $+60.66$ & $+29.79$ & $+31.66$ & $+28.98$ & First methyl homolysis \\
TMIn 2 & $\mathrm{In(CH_3)_2^\bullet \to InCH_3 + CH_3^\bullet}$ & $+26.87$ & $+33.53$ & $-5.76$ & $-8.78$ & Rapid cascade to MMIn \\
TMIn 3 & $\mathrm{InCH_3 \to In(g) + CH_3^\bullet}$ & $+54.47$ & $+24.02$ & $+31.09$ & $+28.93$ & Accelerates at $100\ \mathrm{kPa}$ \\
In Nucl. & $\mathrm{2\,In(g) \to In_2(g)}$ & $-31.55$ & $-20.56$ & $-11.54$ & $-9.69$ & Candidate nucleation seed \\
\addlinespace
TMGa Hom. & $\mathrm{Ga(CH_3)_3 \to Ga(CH_3)_2^\bullet + CH_3^\bullet}$ & $+75.10$ & $+39.45$ & $+36.71$ & $+33.16$ & In $\mathrm{N_2}$: $520\text{--}740\,^\circ\mathrm{C} \to \mathrm{C_2H_y}$ \cite{Ye2020} \\
TMGa Hyd. & $\mathrm{Ga(CH_3)_3 + H^\bullet \to Ga(CH_3)_2^\bullet + CH_4}$ & $-26.67$ & $+9.88$ & $-36.29$ & $-37.18$ & In $\mathrm{H_2}$: $490\,^\circ\mathrm{C} \to$ inert $\mathrm{CH_4}$ \cite{Ye2020} \\
$\mathrm{CH_3}$ Rec. & $\mathrm{2\,CH_3^\bullet \to C_2H_6}$ & $-88.91$ & $-39.02$ & $-50.95$ & $-47.43$ & Main TMGa product in $\mathrm{N_2}$ ($<660\,^\circ\mathrm{C}$) \\
$\mathrm{C_2H_6}$ Dec. & $\mathrm{C_2H_6 \to C_2H_4 + H_2}$ & $+37.57$ & $+29.21$ & $+9.14$ & $+6.51$ & Cracks $>660\,^\circ\mathrm{C}$ at low $P_{\mathrm{H_2}}$ (C dopant) \\
$\mathrm{C_2H_4}$ Dec. & $\mathrm{C_2H_4 \to C_2H_2 + H_2}$ & $+49.06$ & $+26.55$ & $+23.23$ & $+20.84$ & Suppressed $<800\,^\circ\mathrm{C}$; $\mathrm{C_2H_2}$ $>1000\,^\circ\mathrm{C}$ \\
$\mathrm{NH_3}$ Hom. & $\mathrm{NH_3 \to NH_2^\bullet + H^\bullet}$ & $+103.72$ & $+27.94$ & $+76.52$ & $+74.01$ & $4.50\ \mathrm{eV}$ BDE; $<1\text{--}2\%$ cracking \cite{Ye2019} \\
$\mathrm{H_2}$ Etch & $\mathrm{InN(s) + \frac{3}{2}H_2 \to In(l) + NH_3}$ & $-4.13$ & $+2.85$ & $-5.88$ & $-5.86$ & Favorable in $\mathrm{H_2}$; reversed in $\mathrm{N_2}$ (via $Q$) \\
\end{tabular}
\end{ruledtabular}
\end{table*}

\begin{figure*}[t]
\centering
\includegraphics[width=0.92\textwidth]{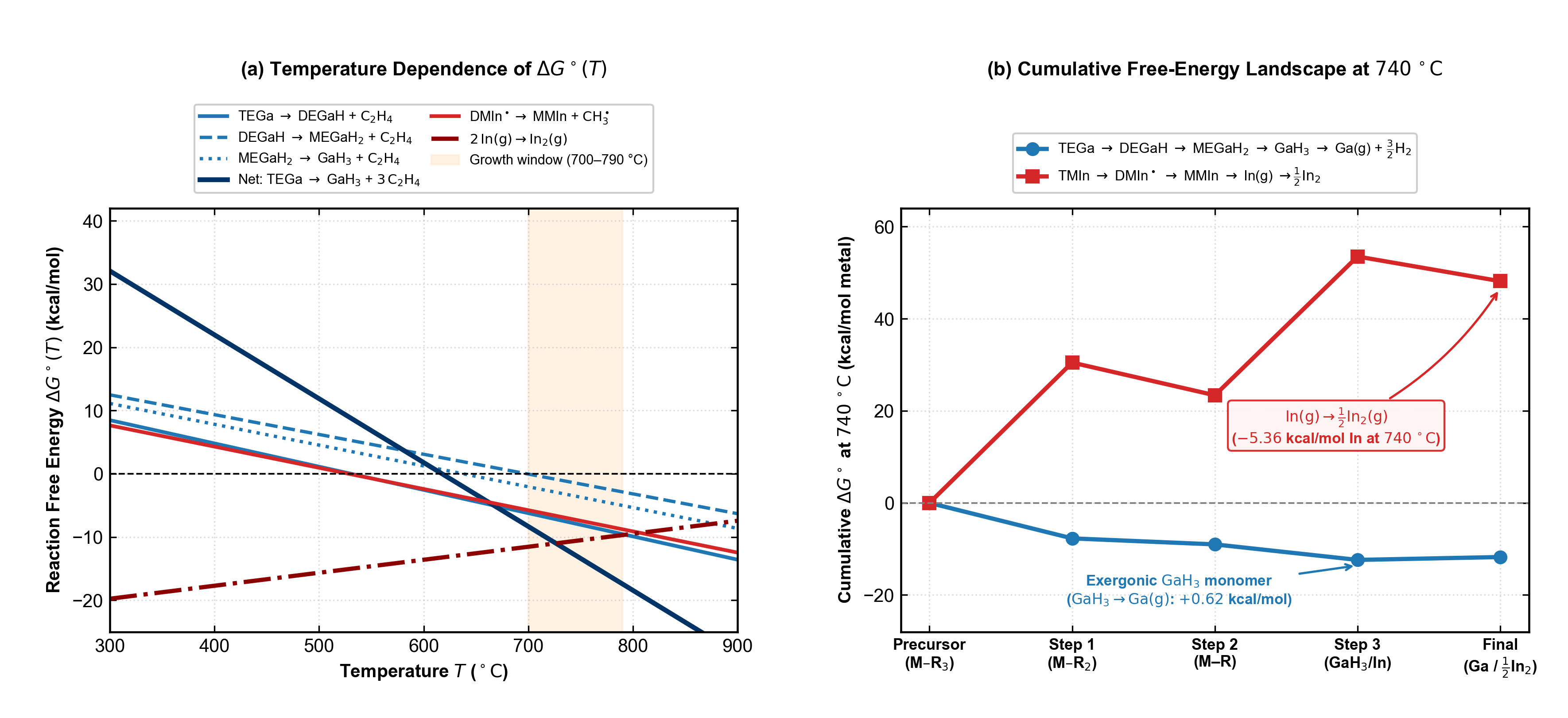}
\caption{\label{fig:fig2}Stepwise gas-phase pyrolysis thermochemistry of TEGa and TMIn (consistent with Table~\ref{tab:stepwise}). (a) Temperature-dependent reaction Gibbs free energies $\Delta G^\circ(T)$ across $300\text{--}900\,^\circ\mathrm{C}$, with the $700\text{--}790\,^\circ\mathrm{C}$ growth window shaded. (b) Cumulative free-energy landscape per mole of group-III metal at $740\,^\circ\mathrm{C}$: TEGa cascades exergonically to volatile $\mathrm{GaH_3}$ ($\mathrm{GaH_3 \to Ga(g) + \frac{3}{2}H_2}$ is $+0.62\ \mathrm{kcal/mol}$), whereas TMIn decomposes to $\mathrm{In(g)}$ with $\mathrm{In(g) \to \frac{1}{2}In_2(g)}$ yielding $-5.36\ \mathrm{kcal/mol\ In}$.}
\end{figure*}

A central question raised by atmospheric-pressure MOVPE experiments \cite{Imura2026} is why $\gamma_{\mathrm{Ga}}$ increases mildly from $0.127$ to $0.142\ \mathrm{nm/\mu mol}$ across $700\text{--}790\,^\circ\mathrm{C}$, whereas $\gamma_{\mathrm{In}}$ is $5\text{--}10\times$ smaller ($0.028\ \mathrm{nm/\mu mol}$ at $700\,^\circ\mathrm{C}$) and drops by half to $0.014\ \mathrm{nm/\mu mol}$ at $790\,^\circ\mathrm{C}$. Gas-phase diffusion coefficients of TEGa and TMIn differ by less than $15\%$ and cannot explain this order-of-magnitude disparity.

Our stepwise thermochemical calculations (Table~\ref{tab:stepwise} and Fig.~\ref{fig:fig2}) identify the governing chemical mechanisms:
\begin{enumerate}
    \item \textit{TEGa $\beta$-elimination thermochemistry}: All three $\beta$-hydride elimination steps of TEGa exhibit low enthalpies ($\Delta H^\circ_{298} = 29.6\text{--}30.5\ \mathrm{kcal/mol}$) and large positive entropies ($+31.3\text{--}36.8\ \mathrm{cal/(mol\cdot K)}$), consistent with mass-spectrometric and quantum-chemical studies of low-temperature TEGa $\beta$-elimination toward $\mathrm{GaH_3}$ \cite{Yoshida1985,Stegmueller2014}. Under constant $\Delta H^\circ_{298}, \Delta S^\circ_{298}$, standard $\Delta G^\circ_{\mathrm{step2}}$ shifts from $-0.05\ \mathrm{kcal/mol}$ ($700\,^\circ\mathrm{C}$) to $-2.87\ \mathrm{kcal/mol}$ ($790\,^\circ\mathrm{C}$), while exact RRHO $\Delta C_p$ corrections yield $+1.73$ and $-0.65\ \mathrm{kcal/mol}$. Crucially, under actual reactor partial pressures without external $\mathrm{C_2H_4}$ feed ($Q = p_{\mathrm{MEGaH_2}} p_{\mathrm{C_2H_4}} / (p_{\mathrm{DEGaH}} p^\circ) \sim 10^{-4}\text{--}10^{-2}$), $\Delta G = \Delta G^\circ + RT\ln Q$ is strongly exergonic at both temperatures ($-17.9\text{ to }-9.0\ \mathrm{kcal/mol}$ at $700\,^\circ\mathrm{C}$ and $-22.3\text{ to }-12.6\ \mathrm{kcal/mol}$ at $790\,^\circ\mathrm{C}$ under constant $\Delta H,\Delta S$; $-16.1\text{ to }-7.2$ and $-20.1\text{ to }-10.4\ \mathrm{kcal/mol}$ with exact RRHO; Supplemental Table~S3). Thus, Step~2 equilibrium alone would already drive near-complete conversion at $700\,^\circ\mathrm{C}$ and cannot by itself explain the observed $+12\%$ rise in $\gamma_{\mathrm{Ga}}(T)$---which Ref.~\cite{Imura2026} interprets as gas-phase mass-transport-limited growth; accordingly, Eq.~(3) in Sec.~V is treated strictly as an empirical parameterization.
    \item \textit{Atmospheric-pressure TMIn depletion and linearity constraints}: Following first methyl cleavage ($\Delta H^\circ_{298} = +60.66\ \mathrm{kcal/mol}$), Step~2 ($\mathrm{DMIn^\bullet \to MMIn + CH_3^\bullet}$) is strongly exergonic ($\Delta G^\circ = -5.76$ to $-8.78\ \mathrm{kcal/mol}$), cascading rapidly to monomethylindium ($\mathrm{InCH_3}$). Although our DFT-calculated dimerization $\mathrm{2\,In(g) \rightleftharpoons In_2(g)}$ is exothermic ($\Delta H^\circ_{298} = -31.55\ \mathrm{kcal/mol}$, $\Delta G^\circ = -11.54$ to $-9.69\ \mathrm{kcal/mol}$), ideal-gas equilibrium at $p_{\mathrm{In}}/p^\circ = 10^{-5}$ gives a dimer atom fraction of only $0.78\%$ ($700\,^\circ\mathrm{C}$) and $0.20\%$ ($790\,^\circ\mathrm{C}$), decreasing with temperature. Adopting the experimental Knudsen-cell dissociation energy $D_0^\circ(\mathrm{In_2}) = 74.4 \pm 5.7\ \mathrm{kJ/mol}$ ($\Delta H^\circ_{298} \approx -18.5\ \mathrm{kcal/mol}$) \cite{Balducci1998} shifts $\Delta G^\circ$ to $+1.51\text{ to }+3.36\ \mathrm{kcal/mol}$ and lowers the equilibrium dimer fraction below $0.002\%$ (Supplemental Table~S3). Moreover, a pure bimolecular sink ($dC/dt = -2kC^2$, $C_{\mathrm{out}}/C_{\mathrm{in}} = [1 + 2k\tau C_{\mathrm{in}}]^{-1}$) tuned to $85\%$ depletion at $f_{\mathrm{In}} = 28\ \mu\mathrm{mol/min}$ causes $C_{\mathrm{out}}/C_{\mathrm{in}}$ to drop fivefold ($0.261 \to 0.056$, $R^2_{\mathrm{lin}} = 0.828$) across $f_{\mathrm{In}} = 14\text{--}84\ \mu\mathrm{mol/min}$, contradicting observed flow linearity. The linear growth regime (consistent with linear component growth-rate addition in MOVPE \cite{Ou1998}, where the effective relative incorporation efficiency $\gamma_{\mathrm{In}}/\gamma_{\mathrm{Ga}}$ halves from $21.8\%$ to $10.2\%$ across $700\text{--}790\,^\circ\mathrm{C}$, i.e., an apparent $78\text{--}90\%$ reduction) therefore rules out the tested reversible $\mathrm{In_2}$ dimerization and simple second-order condensation, favoring an effective first-order loss channel. Growth-rate linearity alone cannot distinguish gas-phase first-order loss (such as MMIn cleavage followed by wall or nanoparticle loss \cite{Creighton2008,Fu2016}) from surface first-order desorption; notably, two-heater MOVPE experiments \cite{Fu2016} extracted substantially higher activation energies for gas-phase parasitic loss ($1.48\ \mathrm{eV} = 34.2\ \mathrm{kcal/mol}$) and surface loss ($1.21\ \mathrm{eV}$) than our empirical effective $E_{\mathrm{par}} = 0.413\ \mathrm{eV}$, underscoring that $E_{\mathrm{par}}$ is an effective reactor-specific parameter rather than a single elementary barrier. Ohkawa \textit{et al.} \cite{Ohkawa2019} modeled precursor decomposition and atomic In re-evaporation in a $\mathrm{TMGa/TMIn/NH_3}$ system. Here, we use TEGa as the Ga precursor and examine how the observed flow linearity constrains possible In-loss mechanisms.
    \item \textit{Carrier-gas and precursor chemistry}: Koukitu \textit{et al.} \cite{Koukitu1999} analyzed the role of hydrogen in the MOVPE of group-III nitrides from a thermodynamic perspective. Here, we re-evaluate $\mathrm{H_2}$-assisted InN etching using a calorimetrically determined formation enthalpy of InN \cite{Ranade2001}. For the $\mathrm{N_2}$ carrier case, we estimate partial pressures from the flow ratio in Ref.~\cite{Imura2026}, assuming $1\text{--}2\%$ $\mathrm{NH_3}$ decomposition. For $\mathrm{H_2}$-assisted etching $\mathrm{InN(s) + \frac{3}{2}H_2(g) \to In(l) + NH_3(g)}$, integrating the primary-source data in Sec.~II.B (converted to $P^\circ = 1\ \mathrm{atm}$) yields standard $\Delta G^\circ = -5.88 \pm 2.20\ \mathrm{kcal/mol}$ ($-24.60\ \mathrm{kJ/mol}$) at $700\,^\circ\mathrm{C}$ and $-5.86 \pm 2.20\ \mathrm{kcal/mol}$ ($-24.51\ \mathrm{kJ/mol}$) at $790\,^\circ\mathrm{C}$ (Table~\ref{tab:stepwise}; Supplemental Table~S3). Using estimated reactor partial pressures, we evaluate the effect of the carrier gas through the reaction quotient $Q = (p_{\mathrm{NH_3}}/p^\circ)/(p_{\mathrm{H_2}}/p^\circ)^{3/2}$: in $\mathrm{H_2}$ carrier gas ($p_{\mathrm{NH_3}} \approx 0.20, p_{\mathrm{H_2}} \approx 0.80\ \mathrm{atm}$), $\Delta G = -8.34$ to $-8.55\ \mathrm{kcal/mol}$ (favorable for etching), whereas in $\mathrm{N_2}$ carrier gas at Ref.~\cite{Imura2026}'s flow ratio ($p_{\mathrm{NH_3}} \approx 0.33\ \mathrm{atm}$, approximating $p_{\mathrm{H_2}}$ from $1\text{--}2\%$ $\mathrm{NH_3}$ cracking while neglecting $\mathrm{NH_3}$ consumption and total-mole increase), $RT\ln Q$ flips $\Delta G$ to $+5.37\text{ to }+8.62\ \mathrm{kcal/mol}$ ($+5.85\text{ to }+9.15\ \mathrm{kcal/mol}$ at $p_{\mathrm{NH_3}} = 0.20\ \mathrm{atm}$), thermodynamically suppressing $\mathrm{H_2}$-assisted etching (though thermal decomposition $\mathrm{InN(s) \to In(l) + \frac{1}{2}N_2(g)}$ remains possible in $\mathrm{N_2}$). At an $\mathrm{NH_3}$ partial pressure of $0.33\ \mathrm{atm}$, the estimated $\mathrm{H_2}$ partial pressure at which $\Delta G$ vanishes ($p_{\mathrm{H_2},\mathrm{crit}}/p^\circ = [(p_{\mathrm{NH_3}}/p^\circ)\exp(\Delta G^\circ/RT)]^{2/3}$) is about $0.063\ \mathrm{atm}$ at $700\,^\circ\mathrm{C}$ and $0.075\ \mathrm{atm}$ at $790\,^\circ\mathrm{C}$ (spanning roughly $0.030\text{--}0.134\ \mathrm{atm}$ and $0.038\text{--}0.151\ \mathrm{atm}$ under the $\pm 2.20\ \mathrm{kcal/mol}$ $\Delta_f H^\circ_{298}(\mathrm{InN})$ uncertainty). Adopting the lower $S^\circ_{298}(\mathrm{InN}) = 31.6\ \mathrm{J/(mol\cdot K)}$ \cite{Onderka2002} shifts $\Delta G^\circ$ to $-8.42$ and $-8.63\ \mathrm{kcal/mol}$ and lowers $p_{\mathrm{H_2},\mathrm{crit}}$ to $0.026$ and $0.031\ \mathrm{atm}$, while keeping the $\mathrm{N_2}$-carrier central values endergonic ($+2.83$ to $+5.85\ \mathrm{kcal/mol}$; Supplemental Table~S3). These values mark a thermodynamic crossover for the assumed reaction and do not predict the onset of measurable etching. In addition to bulk $\mathrm{H_2}$-assisted etching equilibrium, experiments show that $\mathrm{H_2}$ strongly suppresses In incorporation \cite{Piner1997}, and ab initio surface-thermodynamic studies indicate that changes in $\mathrm{NH_2}$ and $\mathrm{NH_3}$ surface coverages under $\mathrm{H_2}$ can weaken In adsorption \cite{Kempisty2023}; the relative contribution of bulk etching versus surface-termination effects cannot be determined from equilibrium calculations alone. Yamamoto \textit{et al.} \cite{Yamamoto2016cat} reported that catalytic enhancement of $\mathrm{NH_3}$ decomposition strongly suppressed InN deposition at $550\,^\circ\mathrm{C}$ and above. They attributed this suppression to hydrogen etching, an interpretation qualitatively consistent with the thermodynamic analysis of Koukitu \textit{et al.} \cite{Koukitu1999} and with our calculations. High-resolution ($0.002\ \mathrm{u}$) time-of-flight mass spectrometry (TOF-MS) at $99\ \mathrm{kPa}$ \cite{Ye2019} established that in a metal-free quartz reactor under $\mathrm{N_2}$, gas-phase $\mathrm{NH_3}$ decomposition starts around $700\,^\circ\mathrm{C}$ with a surface-assisted activation energy of $0.965 \pm 0.004\ \mathrm{eV}$ (far below our calculated homogeneous $\mathrm{N\text{-}H}$ bond enthalpy of $+103.72\ \mathrm{kcal/mol} = 4.50\ \mathrm{eV}$), remaining $<1\text{--}2\%$ across $700\text{--}790\,^\circ\mathrm{C}$ and reaching only $25.5\%$ even at $1200\,^\circ\mathrm{C}$ (consistent with the need for $\mathrm{NH_3}$ decomposition catalysts to enable low-temperature binary InN MOVPE \cite{Yamamoto2016cat}). This is corroborated by \textit{in situ} laser-scattering experiments showing that $\mathrm{H_2}$ treatment removes In droplets and blueshifts quantum-well emission far faster than thermal annealing alone \cite{Yamamoto2016}. Complementary TOF-MS studies of TMGa \cite{Ye2020,Nagamatsu2017} further showed that (i) gas-phase $\mathrm{DMG:NH_3}$ adduct signals are $\sim 10^3\times$ weaker than monomer DMG in commercial fast-flow MOVPE reactors \cite{Nagamatsu2017} (justifying our monomer pyrolysis framework), and (ii) whereas TMGa completes hydrogenolysis in $\mathrm{H_2}$ by $490\,^\circ\mathrm{C}$ to inert $\mathrm{CH_4}$ ($\Delta H^\circ_{298} = -26.67\ \mathrm{kcal/mol}$ with active $\mathrm{H^\bullet}$, Table~\ref{tab:stepwise}), in $\mathrm{N_2}$ and fast-flow reactors it stalls at a stable monomethylgallium ($\mathrm{CH_3Ga}$) plateau across $700\text{--}900\,^\circ\mathrm{C}$ \cite{Nagamatsu2017} while releasing $\mathrm{CH_3^\bullet}$ radicals that recombine into $\mathrm{C_2H_6}$ ($\Delta H^\circ_{298} = -88.91\ \mathrm{kcal/mol}$) and crack above $660\,^\circ\mathrm{C}$ into unsaturated $\mathrm{C_2H_4}$ and $\mathrm{C_2H_2}$ unless $\mathrm{H_2/TMGa} > 300$ \cite{Ye2020}. Using TEGa avoids $\mathrm{CH_3^\bullet}$ radical polymerization and favors efficient low-temperature conversion toward $\mathrm{GaH_3}$; at $700\text{--}790\,^\circ\mathrm{C}$, secondary cracking of TEGa's $\mathrm{C_2H_4}$ byproduct to $\mathrm{C_2H_2}$ remains strongly endergonic ($\Delta G^\circ = +23.23$ to $+20.84\ \mathrm{kcal/mol}$), though we note that TEGa still generates $\mathrm{C_2H_4}$ and TMIn releases $\mathrm{CH_3^\bullet}$, so definitive proof of carbon-incorporation thresholds requires same-reactor SIMS comparisons.
\end{enumerate}

\section{Quantitative Benchmark Against 100 kPa Superlattice Growth Data}

\begin{figure*}[t]
\centering
\includegraphics[width=0.92\textwidth]{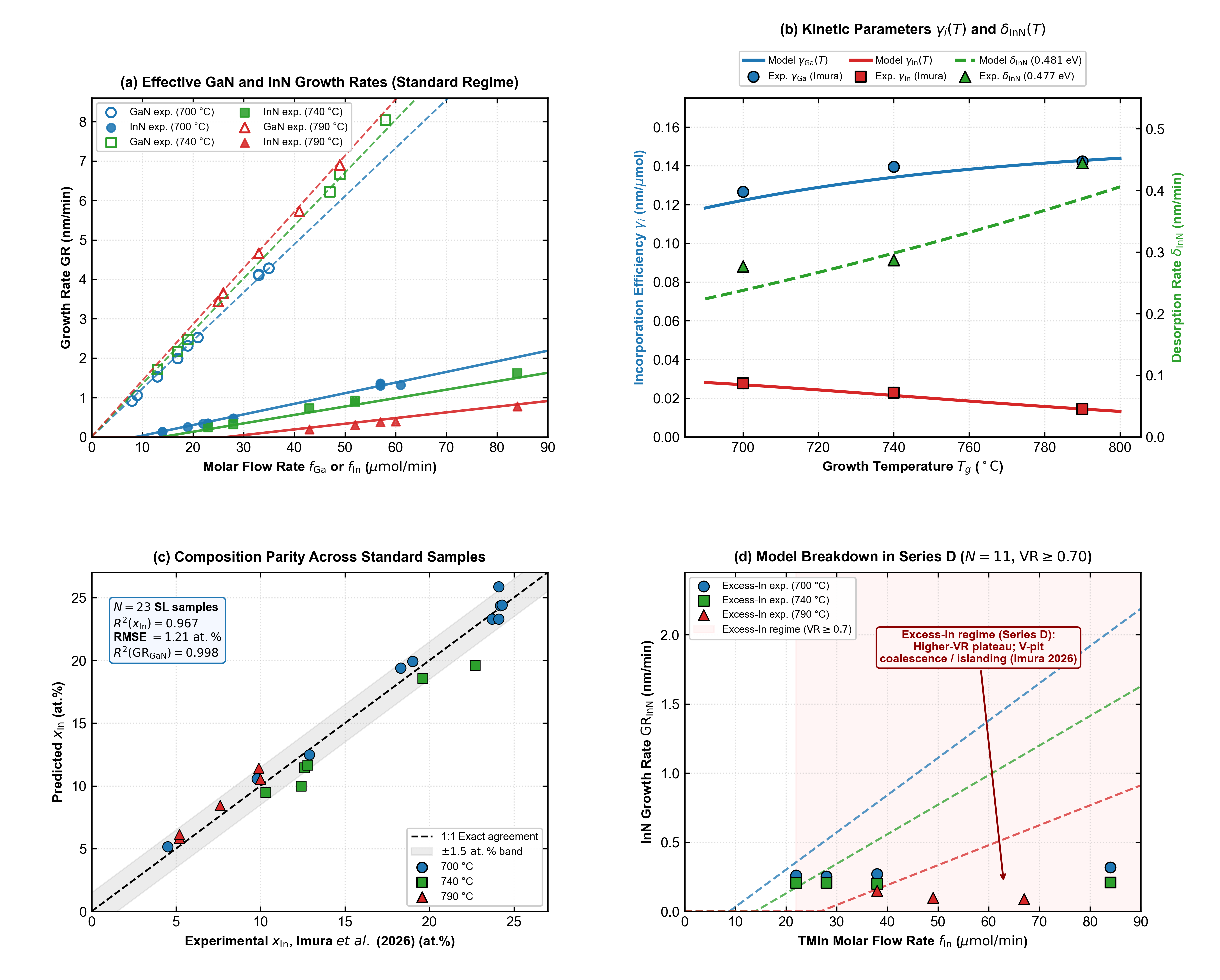}
\caption{\label{fig:fig3}Quantitative benchmark of the empirical kinetic parameterization (with fixed ab initio energetic scales) against the experimental GaN/$\mathrm{In}_x\mathrm{Ga}_{1-x}\mathrm{N}$ SL dataset (taken from Table~IV of Ref.~\cite{Imura2026}). (a) Effective GaN and InN growth rates versus molar flow rates $f_{\mathrm{Ga}}, f_{\mathrm{In}}$ at $700, 740$, and $790\,^\circ\mathrm{C}$ (Series~A--C, $N=23$). (b) Temperature dependence of $\gamma_{\mathrm{Ga}}(T)$, $\gamma_{\mathrm{In}}(T)$, and $\delta_{\mathrm{InN}}(T)$ with fixed $\Delta G_{\mathrm{step2}}(T) = 30.45 - 0.03134\,T\ \mathrm{kcal/mol}$ and $E_a = \Delta D_e = 0.481\ \mathrm{eV}$. (c) Composition parity across all 23 Series~A--C samples ($R^2 = 0.967$, $\mathrm{RMSE} = 1.21\ \mathrm{at.\%}$). (d) Comparison of the 11 Series~D excess-In samples ($\mathrm{VR} \ge 0.704$, fixed $f_{\mathrm{Ga}} = 9, 16\ \mu\mathrm{mol/min}$) against extrapolated linear curves; boundary points D2.1 and D3.1 remain near or above the extrapolation while higher-$\mathrm{VR}$ points plateau well below (Supplemental Table~S1b).}
\end{figure*}

\begin{table}[b]
\scriptsize
\setlength{\tabcolsep}{2.2pt}
\caption{\label{tab:benchmark}Comparison of experimental linear-fit parameters (Series~A--C, $N=23$ \cite{Imura2026}) against the refitted empirical $100\ \mathrm{kPa}$ kinetic model ($\Delta G_{\mathrm{step2}} = 30.45 - 0.03134\,T\ \mathrm{kcal/mol}$, and $E_a$ was fixed to the calculated gas-phase bond-energy difference of $0.481\ \mathrm{eV}$ as a reference hypothesis; six fitted constants $C_0 = 0.1499\ \mathrm{nm/\mu mol}$, $c_2 = 0.2253$, $\delta_{\mathrm{GaN}} = 0.0000\ \mathrm{nm/min}$, $\xi_0 = 1.5115$, $E_{\mathrm{par}} = 0.4127\ \mathrm{eV}$, $\delta_0 = 0.2378\ \mathrm{nm/min}$ at $T_0 = 973.15\ \mathrm{K}$, $T_{\mathrm{ref}} = 1013.15\ \mathrm{K}$). All tabulated model values are reproduced directly by plugging these printed parameters into Eqs.~(3)--(5). Overall fidelity: $R^2(\mathrm{GR}_{\mathrm{GaN}}) = 0.998$ ($\mathrm{RMSE}=0.092\ \mathrm{nm/min}$), $R^2(\mathrm{GR}_{\mathrm{InN}}) = 0.982$ ($0.061\ \mathrm{nm/min}$), and $R^2(x_{\mathrm{In}}) = 0.967$ ($\mathrm{RMSE}=1.21\ \mathrm{at.\%}$).}
\begin{ruledtabular}
\begin{tabular}{lcccccc}
$T_g$ & \multicolumn{2}{c}{$\gamma_{\mathrm{Ga}}$ ($\mathrm{nm/\mu mol}$)} & \multicolumn{2}{c}{$\gamma_{\mathrm{In}}$ ($\mathrm{nm/\mu mol}$)} & \multicolumn{2}{c}{$\delta_{\mathrm{InN}}$ ($\mathrm{nm/min}$)} \\
($^\circ\mathrm{C}$) & Exp. & Mod. & Exp. & Mod. & Exp. & Mod. \\
\hline
$700$ & $0.1266$ & $0.1222$ & $0.0276$ & $0.0269$ & $0.277$ & $0.238$ \\
$740$ & $0.1395$ & $0.1341$ & $0.0228$ & $0.0214$ & $0.287$ & $0.298$ \\
$790$ & $0.1423$ & $0.1427$ & $0.0144$ & $0.0144$ & $0.445$ & $0.386$ \\
\end{tabular}
\end{ruledtabular}
\end{table}

To assess the quantitative performance and identifiability of the proposed kinetic models at atmospheric pressure ($100\ \mathrm{kPa}$, distinct from lower-pressure $150\ \mathrm{Torr}$ MOVPE studies of intermediate-composition InGaN \cite{Yamamoto2013}), we use all 34 experimental GaN/$\mathrm{In}_x\mathrm{Ga}_{1-x}\mathrm{N}$ SL samples taken from Table~IV of Ref.~\cite{Imura2026} (complete listing in Supplemental Tables~S1a and S1b), following Ref.~\cite{Imura2026}'s grouping into 23 Series~A--C samples (A, B1--B2, C1.1--C3.5) and 11 Series~D samples (D1.1--D3.3, fixed $f_{\mathrm{Ga}} = 9$ or $16\ \mu\mathrm{mol/min}$, unrounded $\mathrm{VR} = 0.704\text{--}0.903$). Crucially, samples C1.8 ($x_{\mathrm{In}} = 0.243$) and D1.1 ($x_{\mathrm{In}} = 0.197$) share the same nominal growth temperature and precursor flow rates ($700\,^\circ\mathrm{C}$, $f_{\mathrm{Ga}} = 9$, $f_{\mathrm{In}} = 22\ \mu\mathrm{mol/min}$, $f_{\mathrm{NH_3}} = 0.357\ \mathrm{mol/min}$, $\mathrm{VR} = 0.710$) but differ in well growth time ($99$ and $122\ \mathrm{s}$) and GaN barrier growth time ($395$ and $426\ \mathrm{s}$). The InN component thicknesses reported in Ref.~\cite{Imura2026} are similar ($0.56$ and $0.53\ \mathrm{nm}$), whereas the GaN component thickness increases from $1.74$ to $2.16\ \mathrm{nm}$, approximately in proportion to well growth time. This suggests that time-dependent In incorporation near the growth-regime boundary merits investigation, although two samples cannot distinguish it from run-to-run variation or measurement uncertainty. Neither our linear fit (predicting $x_{\mathrm{In}} = 0.244$) nor our steady-state droplet-onset model ($k_{\mathrm{crit}} = 0.076\ \mathrm{s}^{-1}$ for both) can distinguish them; their $4.6\ \mathrm{at.\%}$ difference exceeds the in-sample $\mathrm{RMSE}$ of $1.21\ \mathrm{at.\%}$ and may reflect the recorded differences in well and barrier growth times, unrecorded differences in growth conditions, run-to-run variation, or measurement uncertainty. Across the 23 Series~A--C samples, the Pearson correlation between well growth duration and composition residuals for model M3a was negligible ($r = 0.018$). This result does not exclude a duration-dependent effect near the growth-regime boundary. Four-case sensitivity refits (Supplemental Table~S2; all model-specific parameter estimates in Supplemental Table~S6) give $\mathrm{RMSE}(x_{\mathrm{In}}) = 1.21\ \mathrm{at.\%}$ (C1.8 only, $N=23$), $1.23\ \mathrm{at.\%}$ (both excluded, $N=22$), $1.48\ \mathrm{at.\%}$ (both included, $N=24$), and $1.51\ \mathrm{at.\%}$ (D1.1 only, $N=23$), with the $700\,^\circ\mathrm{C}$ experimental intercept magnitude $\delta_{\mathrm{InN}}$ shifting from $0.277$ to $0.292\ \mathrm{nm/min}$. Direct equal-weight Arrhenius regression of the three Series~A--C experimental intercept magnitudes $\delta_{\mathrm{InN}}$ ($0.277, 0.287, 0.445\ \mathrm{nm/min}$ at $700, 740, 790\,^\circ\mathrm{C}$) yields $E_a^{\mathrm{exp}} = 0.477\ \mathrm{eV}$ ($R^2_{\mathrm{Arr}} = 0.835$, $1$ degree of freedom; pairwise slopes $0.074\ \mathrm{eV}$ for $700\text{--}740\,^\circ\mathrm{C}$ and $0.814\ \mathrm{eV}$ for $740\text{--}790\,^\circ\mathrm{C}$). Sample-level bootstrap resampling stratified by temperature (2000 resamples preserving slope--intercept covariance; applying a numerical exclusion threshold $\delta_{\mathrm{InN}} \le 0.01\ \mathrm{nm/min}$ to prevent non-positive or near-zero values of $\delta_{\mathrm{InN}}$ from causing logarithmic divergence in Arrhenius regression, leaving 1977 valid draws) yields a median of $0.448\ \mathrm{eV}$ and a $95\%$ confidence interval of $[0.04, 0.72]\ \mathrm{eV}$. Thus, while our ab initio bond-energy differences ($\Delta D_e = 0.481\ \mathrm{eV}$, $|\Delta E_{\mathrm{ads}}| = 0.485\ \mathrm{eV}$) are comparable in magnitude to the empirical apparent barrier (note that including atomic spin--orbit splitting increases $\Delta D_e$ from $0.481\ \mathrm{eV}$ to $\approx 0.60\ \mathrm{eV}$), three temperatures alone cannot discriminate $4\ \mathrm{meV}$ precision or rule out temperature-dependent curvature.

We formulate $\gamma_i(T)$ and $\delta_{i\text{-}\mathrm{N}}(T)$ in Eq.~(\ref{eq:imura}) as an empirical kinetic parameterization anchored to two fixed energetic scales from Table~\ref{tab:stepwise} and Eq.~(2):
\begin{align}
    \gamma_{\mathrm{Ga}}(T) &= C_0 (T/T_{\mathrm{ref}})^{\beta} \bigl[1 + c_2 e^{\Delta G_{\mathrm{step2}}(T)/RT}\bigr]^{-1}, \\
    \gamma_{\mathrm{In}}(T) &= \gamma_{\mathrm{Ga}}(T) \exp\!\left[-\xi_0 \exp\!\left(\tfrac{E_{\mathrm{par}}}{k_B}\bigl(\tfrac{1}{T_0}-\tfrac{1}{T}\bigr)\right)\right], \\
    \delta_{\mathrm{InN}}(T) &= \delta_0 \exp\!\left[-\tfrac{E_a}{k_B}\bigl(\tfrac{1}{T}-\tfrac{1}{T_0}\bigr)\right],
\end{align}
where $\Delta G_{\mathrm{step2}}(T) = 30.45 - 0.03134\,T\ \mathrm{kcal/mol}$ and $E_a = \Delta D_e = 0.481\ \mathrm{eV}$ are held fixed ($T_0 = 973.15\ \mathrm{K}$, $T_{\mathrm{ref}} = 1013.15\ \mathrm{K}$, empirical transport exponent $\beta = 0.15$), while the six empirical constants ($C_0, c_2, \delta_{\mathrm{GaN}}, \xi_0, E_{\mathrm{par}}, \delta_0$, listed in Table~\ref{tab:benchmark}; $E_{\mathrm{par}} = 0.413\ \mathrm{eV}$ is an effective empirical In-loss activation energy) are fitted jointly to total growth rate $\mathrm{GR}_{\mathrm{tot}}$ and composition $x_{\mathrm{In}}$ across the 23 Series~A--C samples via a variance-normalized MSE objective. Under this identical objective (model equations and fitted constants are listed in Supplemental Sec.~S2 and Table~S6, and comparison metrics in Table~S2), comparing six model families clarifies both in-sample accuracy and identifiability limits: (i) M1 uses separate linear fits at each temperature (12 parameters in total), without imposing a functional form for the temperature dependence of the coefficients, achieving $\mathrm{RMSE}(x_{\mathrm{In}}) = 0.59\ \mathrm{at.\%}$ (in-sample baseline; no temperature extrapolation); (ii) pure empirical Arrhenius parameterization (M2, 7 parameters) gives $1.45\ \mathrm{at.\%}$ (leave-one-temperature-out [LOTO] $3.44\%$ interpolated, $6.13\text{--}8.58\%$ extrapolated); (iii) Eqs.~(3)--(5) with $\beta = 0.15$ and $\delta_{\mathrm{GaN}} \ge 0$ (M3a, 6 parameters, Table~\ref{tab:benchmark}) achieve $R^2(\mathrm{GR}_{\mathrm{GaN}}) = 0.998$ ($\mathrm{RMSE} = 0.092\ \mathrm{nm/min}$), $R^2(\mathrm{GR}_{\mathrm{InN}}) = 0.982$ ($0.061\ \mathrm{nm/min}$), and $R^2(x_{\mathrm{In}}) = 0.967$ ($1.21\ \mathrm{at.\%}$; LOTO $2.56\%$ interpolated, $5.29\text{--}5.31\%$ extrapolated), while relaxing the nonnegativity constraint on $\delta_{\mathrm{GaN}}$ (M3b) leaves the composition $\mathrm{RMSE}$ essentially unchanged ($1.20\ \mathrm{at.\%}$ for M3b vs.\ $1.21\ \mathrm{at.\%}$ for M3a, contrasting with separate-fit $\delta_{\mathrm{GaN}} \approx 0.12\ \mathrm{nm/min}$) and setting $\beta = 0$ (M3c) slightly improves $\mathrm{RMSE}_x$ to $1.20\ \mathrm{at.\%}$; (iv--v) freeing $E_a$ (M4, 7 parameters) or fixing a constant $\delta_{\mathrm{InN}}$ ($E_a = 0$, M5, 6 parameters) both outperform M3a slightly in objective ($0.03555$ vs.\ $0.03601$), in-sample $\mathrm{RMSE}_x$ ($1.20\ \mathrm{at.\%}$), and LOTO extrapolation ($4.99/4.72\%$ for M5 vs.\ $5.29/5.31\%$ for M3a); and (vi) a 6-parameter purely empirical model with power-law $\gamma_{\mathrm{Ga}}$ and constant $\delta_{\mathrm{InN}}$ using no ab initio inputs (M6) achieves comparable $\mathrm{RMSE}_x = 1.25\ \mathrm{at.\%}$ and slightly lower LOTO extrapolation ($5.19/4.89\%$). Thus, fixing ab initio scales does not statistically outperform simpler empirical fits on three growth temperatures. The fitted energy for the InN intercept varies from $0.029\ \mathrm{eV}$ in M4 ($E_a = 0.0286\ \mathrm{eV}$, composition $\mathrm{RMSE} = 1.20\ \mathrm{at.\%}$) to $1.195\ \mathrm{eV}$ in M2 ($E_3 = 1.1948\ \mathrm{eV}$, composition $\mathrm{RMSE} = 1.45\ \mathrm{at.\%}$, a weaker fit than M4). Together with the shallow objective-function profile, this model dependence limits identification of a unique desorption barrier from three temperatures. Scanning fixed $E_a$ across $0.00\text{--}1.50\ \mathrm{eV}$ (Supplemental Fig.~S1(a)) confirms a flat basin across $0.0\text{--}0.7\ \mathrm{eV}$ ($\mathrm{RMSE}_x = 1.20\text{--}1.22\ \mathrm{at.\%}$, rising to $1.40\ \mathrm{at.\%}$ at $1.506\ \mathrm{eV}$), and refitting with exact RRHO $\Delta G_{\mathrm{step2}}(T)$ shifts $c_2$ from $0.2253$ to $0.0944$ at identical accuracy ($1.21\ \mathrm{at.\%}$).

Centered-flow regression tests ($\mathrm{GR}_{\mathrm{InN}} = a + b u + c v + d u v$, where $u = f_{\mathrm{In}} - \bar{f}_{\mathrm{In}}$, $v = f_{\mathrm{Ga}} - \bar{f}_{\mathrm{Ga}}$, and $\pm$ denotes standard error) give Ga main effects $c = +0.0041 \pm 0.0027$ ($n=12, \mathrm{dof}=8, p=0.16$), $-0.0004 \pm 0.0014$ ($n=6, \mathrm{dof}=2, p=0.80$), and $+0.0010 \pm 0.0010\ \mathrm{nm/\mu mol}$ ($n=5, \mathrm{dof}=1, p=0.52$) at $700, 740$, and $790\,^\circ\mathrm{C}$, all statistically indistinguishable from zero. Evaluating $\mathrm{GR}_{\mathrm{InN}}$ from unrounded $x_{\mathrm{In}} \times \text{well thickness}$ at $790\,^\circ\mathrm{C}$ gives an interaction term $d = (4.8 \pm 4.0)\times 10^{-5}\ \mathrm{nm\cdot min/\mu mol^2}$ ($t = 1.21, p = 0.44, \mathrm{dof} = 1$), confirming no statistically significant departure from independent linear incorporation across all three temperatures (an apparent $t = 2.23$ when using $0.01\ \mathrm{nm}$-rounded $t_{\mathrm{InN}}$ is a rounding artifact). For the 11 Series~D samples [Fig.~\ref{fig:fig3}(d); full residuals in Supplemental Table~S1b], boundary points D2.1 ($740\,^\circ\mathrm{C}, f_{\mathrm{In}} = 22\ \mu\mathrm{mol/min}$: observed $0.208$ vs.\ extrapolated $0.215\ \mathrm{nm/min}$, $-3.1\%$) and D3.1 ($790\,^\circ\mathrm{C}, f_{\mathrm{In}} = 38\ \mu\mathrm{mol/min}$: $0.150$ vs.\ $0.104\ \mathrm{nm/min}$, $+44.8\%$) remain near or above the linear extrapolation, whereas all higher-$\mathrm{VR}$ Series~D points ($\mathrm{VR} \ge 0.75$) fall $41\text{--}87\%$ below and plateau at $0.25\text{--}0.32$ ($700\,^\circ\mathrm{C}$), $0.20\text{--}0.21$ ($740\,^\circ\mathrm{C}$), and $0.09\text{--}0.10\ \mathrm{nm/min}$ ($790\,^\circ\mathrm{C}$). V-pit coalescence and changes in growth morphology have been reported in this regime \cite{Imura2026,Oliver2005}. In segregation on semipolar $(10\bar{1}1)$ facets may promote pit formation \cite{Northrup1999}. These observations alone do not establish the presence of metallic In droplets.

\section{Surface Kinetics, Pair Repulsion, and Droplet-Onset Boundaries}

\begin{table*}[t]
\scriptsize
\setlength{\tabcolsep}{2.6pt}
\caption{\label{tab:surface_dft}GaN$(0001)$ surface energetics and Bader charges from DFT slab calculations with $0.75\,e$ pseudohydrogen bottom passivation and dipole correction.}
\begin{ruledtabular}
\begin{tabular}{lccl}
Surface Process on GaN$(0001)$ & Energy (eV) & Bader Charge ($e$) & Physical Implication \\
\hline
Ga / In adatom $E_{\mathrm{ads}}$ (T4) & $-3.868$ / $-3.383$ & $q_{\mathrm{In}} = +0.112$ & $E_{\mathrm{ads}}(\mathrm{In})-E_{\mathrm{ads}}(\mathrm{Ga}) = +0.485\ \mathrm{eV}$ \\
Isolated surface In sub.\ ($x_{\mathrm{surf}}=0.25$) & $E_{\mathrm{sub},1} = -1.140$ & $q_{\mathrm{In}} = +0.535$ & Strongly stabilized vs.\ bulk GaN/InN exchange \\
Adjacent In--In pair ($x_{\mathrm{surf}}=0.50$) & $+0.387$/cell ($\approx 0.19$/link) & $q_{\mathrm{In}} = +0.803$ & 2nd sub.\ $-0.753\ \mathrm{eV}$; $4.4\,k_B T$/cell ($2.2\,k_B T$/link) \\
Metallic In bulk $E_{\mathrm{coh}}$ & $2.349$ & $0.000$ & Bulk solid In reference (exp.\ $2.52\ \mathrm{eV/atom}$) \\
$\mathrm{3H(T1)}$ active bare Ga site ($0.25\ \mathrm{ML}$) & $-1.506$ & $q_{\mathrm{In}} = +0.463$ & Strongest site on $\mathrm{3H(T1)}$ ($+0.843\ \mathrm{eV}$ vs.\ bulk In) \\
$\mathrm{3H(T1)}$ H-passivated Ga--H site ($>0.25\ \mathrm{ML}$) & $-0.906$ & $q_{\mathrm{In}} = +0.429$ & $\Delta E_{\mathrm{pass}} = +0.600\ \mathrm{eV}$ ($903:1$ per-site, $301:1$ total) \\
\end{tabular}
\end{ruledtabular}
\end{table*}

\begin{figure*}[t]
\centering
\includegraphics[width=0.98\textwidth]{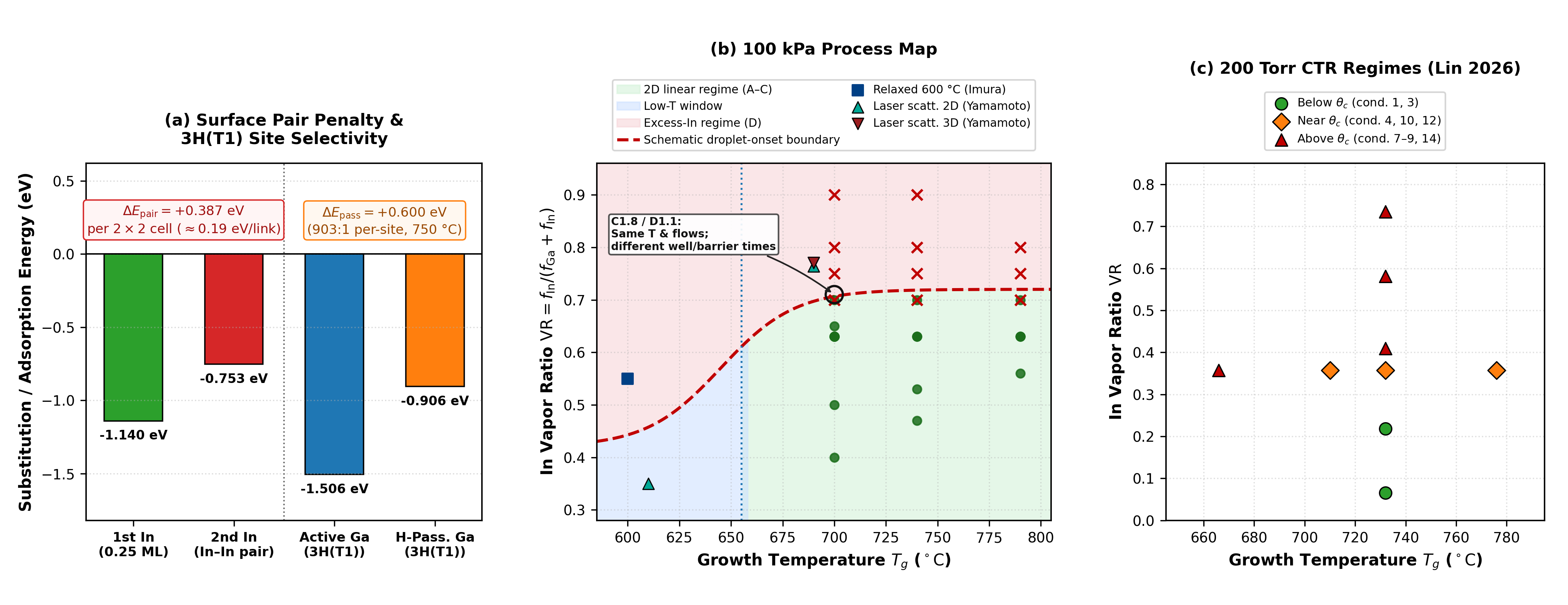}
\caption{\label{fig:fig4}GaN$(0001)$ surface energetics and process-regime maps connecting independent-parallel growth \cite{Imura2026} and Ga-assisted incorporation \cite{Lin2026}. (a) Surface In substitution energies showing the lateral In--In pair penalty ($\Delta E_{\mathrm{pair}} = +0.387\ \mathrm{eV}$ per $2\times 2$ cell, $\approx 0.19\ \mathrm{eV}$ per nearest-neighbor link; Bader $q_{\mathrm{In}}: +0.54 \to +0.80\,e$) and candidate $\mathrm{3H(T1)}$ adsorption selectivity ($\Delta E_{\mathrm{pass}} = +0.600\ \mathrm{eV}$). (b) $100\ \mathrm{kPa}$ $(T_g, \mathrm{VR})$ process map with schematic droplet-onset boundary overlaying atmospheric-pressure SL data \cite{Imura2026} and \textit{in situ} laser-scattering droplet-threshold data \cite{Yamamoto2016}. (c) Separate $200\ \mathrm{Torr}$ CTR regime classification from published Table~I of Ref.~\cite{Lin2026}: below $\theta_c$ (cond.~1 at $\mathrm{VR}=0.065$, cond.~3 at $0.218$), near $\theta_c$ (cond.~4 at $732\,^\circ\mathrm{C}, 0.357$, $23.1\%$ vs.\ $22.9\%$; cond.~10 at $776\,^\circ\mathrm{C}, 0.357$, $21.0\%$ vs.\ $21.0\%$; cond.~12 at $710\,^\circ\mathrm{C}, 0.357$, $23.7\%$ vs.\ $23.6\%$), and above $\theta_c$ (cond.~8 at $0.409$, cond.~7 at $0.581$, cond.~9 at $0.735$, cond.~14 at $666\,^\circ\mathrm{C}, 0.357$).}
\end{figure*}

Recent \textit{in situ} synchrotron x-ray crystal truncation rod (CTR) measurements ($200\ \mathrm{Torr}$, $939\text{--}1049\ \mathrm{K}$) \cite{Lin2026} introduced a binary Burton--Cabrera--Frank (BCF) model that appears at first glance to conflict with the independent-parallel growth law \cite{Imura2026}: increasing $f_{\mathrm{Ga}}$ at fixed high $f_{\mathrm{In}}$ simultaneously raises $x_{\mathrm{In}}$, enhances the effective In step-attachment coefficient, and suppresses metallic In droplets via \textit{Ga-assisted In incorporation}, bounded by a Langmuir saturation coverage $\theta_{\mathrm{In}}^{\mathrm{sat}} = 0.25\ \mathrm{ML}$ (reported from \textit{in situ} x-ray fluorescence \cite{Jiang2006}) and a condition-dependent kinetic condensation threshold $\theta_{\mathrm{In}}^{\mathrm{crit}}(T, f_{\mathrm{Ga}}) \le \theta_{\mathrm{In}}^{\mathrm{sat}}$ \cite{Lin2026}. Our surface DFT, Bader charge, and rate-equation analyses (Table~\ref{tab:surface_dft} and Fig.~\ref{fig:fig4}) clarify the microscopic relationship and kinetic boundaries connecting both regimes:
\begin{enumerate}
    \item \textit{Unification of independent parallel growth and Ga-assisted incorporation}: Substituting an isolated In atom surrounded by Ga in the top GaN$(0001)$ layer ($x_{\mathrm{surf}} = 0.25$) is strongly exothermic relative to bulk GaN/InN exchange ($E_{\mathrm{sub},1} = -1.140\ \mathrm{eV}$, $q_{\mathrm{In}} = +0.535\,e$). Duff \textit{et al.} \cite{Duff2014} also investigated In incorporation and surface segregation on InGaN surfaces using first-principles calculations. Substituting a \textit{second adjacent} In atom ($x_{\mathrm{surf}} = 0.50$) remains exothermic ($-0.753\ \mathrm{eV}$) relative to bulk binaries, but raises In ionization ($q_{\mathrm{In}} = +0.803\,e$, $+0.268\,e$ per In) and incurs a $2\times 2$ configurational second-difference penalty of
    \begin{align}
        \Delta E_{\mathrm{pair}}(\mathrm{In\text{-}In}) &= E_{x=0.50} + E_{\mathrm{clean}} - 2E_{x=0.25} \nonumber \\
        &= +0.387\ \mathrm{eV}\ \text{per } 2\times 2\ \text{cell}.
    \end{align}
    The configurational energy difference is $0.387\ \mathrm{eV}$ per $2\times 2$ cell ($4.39\,k_B T$ at $750\,^\circ\mathrm{C}$). Counting two nearest-neighbor In--In links per periodic cell (including periodic-boundary links once each, $d_{\mathrm{In\text{-}In}} = 3.216\ \text{\AA}$) gives an effective penalty of approximately $0.19\ \mathrm{eV}$ per link ($0.1935\ \mathrm{eV}$, $2.2\,k_B T$ at $750\,^\circ\mathrm{C}$). The effective energy per link includes relaxation and periodic-image effects rather than isolating a pure two-body interaction (warranting larger $4\times 4$ supercell checks). The positive configurational energy difference indicates an energetic preference for In incorporation adjacent to Ga over the adjacent In--In configuration considered here \cite{Lin2026}. While elastically frustrated rehybridization can impose a $25\%$ compositional ceiling under MBE-like surface reconstructions \cite{Lymperakis2018}, that MBE limit should not be generalized directly to atmospheric-pressure MOVPE. To connect surface coverage $\theta$ directly to growth laws---distinct from earlier coupled mass-transport models emphasizing nitrogen/ammonia surface kinetics \cite{Karpov1999} and rate-equation models of In surface segregation in quantum wells \cite{Karpov2002} (noting that for C1.8 vs.\ D1.1 both well and barrier growth times differ, so their composition difference cannot be attributed solely to segregation)---consider the minimal coupled rate equation
    \begin{equation}
        \frac{d\theta}{dt} = F_{\mathrm{In}} s - J_{\mathrm{des}}(\theta) - k_{\mathrm{step}}(f_{\mathrm{Ga}}) \theta - J_{\mathrm{drop}}(\theta),
    \end{equation}
    where all fluxes are in $\mathrm{ML/s}$ (with arriving flux $F_{\mathrm{In}} s = s_{\mathrm{eff}} f_{\mathrm{In}}$ and growth rates converted via $J\ [\mathrm{ML/s}] = \mathrm{GR}\ [\mathrm{nm/min}]/(60\,h_{\mathrm{ML}})$, $h_{\mathrm{ML}} = 0.26\ \mathrm{nm/ML}$), $k_{\mathrm{step}}(f_{\mathrm{Ga}}) = k_{\min} + (k_{\max}-k_{\min}) f_{\mathrm{Ga}}/(K_{\mathrm{Ga}}+f_{\mathrm{Ga}})$ is saturable Ga-assisted step attachment, and $J_{\mathrm{drop}}(\theta) = k_{\mathrm{nuc}}[\max(0,\theta-\theta_c)]^2$ is droplet condensation. Adopting a single unified saturated desorption law $J_{\mathrm{des}}(\theta) = J_{\max}(T)\,\theta/(K_\theta + \theta)$ and setting $\theta = \theta_c$, $J_{\mathrm{drop}} = 0$, $d\theta/dt = 0$ yields the exact droplet-onset critical flux
    \begin{equation}
        F_{\mathrm{crit}} = \frac{1}{s}\left[\frac{J_{\max}(T)\,\theta_c}{K_\theta + \theta_c} + k_{\mathrm{step}}(f_{\mathrm{Ga}})\,\theta_c\right],
    \end{equation}
    which bridges two physical limits: in the dilute limit ($\theta_c \ll K_\theta$), it recovers the linear-desorption form $F_{\mathrm{crit}} \approx \theta_c (k_{\mathrm{des}} + k_{\mathrm{step}})/s$ with $k_{\mathrm{des}} = J_{\max}/K_\theta$; in the saturated limit ($\theta_c \gg K_\theta$), it approaches $F_{\mathrm{crit}} \approx [J_{\max}(T) + k_{\mathrm{step}}(f_{\mathrm{Ga}})\,\theta_c]/s$, while droplet-free incorporation approaches $J_{\mathrm{inc}} \to s_{\mathrm{eff}} f_{\mathrm{In}} - J_{\max}(T)$, directly explaining the flow-independent negative intercept $-\delta_{\mathrm{InN}}$ while predicting testable low-flux curvature when $\theta \lesssim K_\theta$. Fitting this droplet-free saturated model ($J_{\mathrm{drop}}=0$, fixing $K_\theta = 0.002\ \mathrm{ML}$ and $k_{\mathrm{step}} = 1.0\ \mathrm{s}^{-1}$, fitting $s_{\mathrm{eff}} = 1.83\times 10^{-3}\ \mathrm{ML\cdot s^{-1}/(\mu mol/min)}$ and $J_{\max} = 0.0215\ \mathrm{ML/s} = 0.3354\ \mathrm{nm/min}$) reproduces the 12 $700\,^\circ\mathrm{C}$ Series~A--C samples with $R^2 = 0.995$ ($\mathrm{RMSE} = 0.0352\ \mathrm{nm/min}$ vs.\ $0.0368\ \mathrm{nm/min}$ for a two-parameter linear fit with intercept $-0.277\ \mathrm{nm/min}$; Eq.~(5) gives $-\delta_{\mathrm{InN}} = -0.238\ \mathrm{nm/min}$). Because the $0.0016\ \mathrm{nm/min}$ RMSE difference is indistinguishable within experimental scatter across a broad range of $K = k_{\mathrm{step}} K_\theta$ (Supplemental Fig.~S1(b)), saturated desorption is treated explicitly as a model hypothesis rather than proven by low-flux curvature; likewise, DFT $\Delta E_{\mathrm{pair}} = +0.387\ \mathrm{eV}$ per $2\times 2$ cell and $\Delta E_{\mathrm{pass}} = +0.600\ \mathrm{eV}$ inform the structural interpretation and do not directly determine the empirical parameters in Eqs.~(7)--(8). Defining the surface In incorporation rate as $R_{\mathrm{In}} \equiv R \equiv J_{\mathrm{inc}} = k_{\mathrm{step}} \theta = \mathrm{GR}_{\mathrm{InN}} / (60\,h_{\mathrm{ML}})$ (in $\mathrm{ML/s}$, with $h_{\mathrm{ML}} = 0.26\ \mathrm{nm/ML}$), eliminating $\theta$ in the droplet-free steady state yields $s_{\mathrm{eff}} f_{\mathrm{In}} = J_{\max} R_{\mathrm{In}} / (k_{\mathrm{step}} K_\theta + R_{\mathrm{In}}) + R_{\mathrm{In}}$, so the growth-rate equation depends on $k_{\mathrm{step}}$ and $K_\theta$ only through their product $K = k_{\mathrm{step}} K_\theta$. Independent coverage measurements are therefore required to constrain these parameters separately and test the predicted condensation threshold.

    As a conditional boundary check under the $700\,^\circ\mathrm{C}$ parameters ($\theta_c = 0.25\ \mathrm{ML}$ assumed), $k_{\mathrm{crit}} = [s_{\mathrm{eff}} f_{\mathrm{In}} - J_{\max}\theta_c/(K_\theta+\theta_c)]/\theta_c$ requires $k_A > 0.361\ \mathrm{s}^{-1}$ for droplet-free Sample~A ($f_{\mathrm{In}} = 61, f_{\mathrm{Ga}} = 33\ \mu\mathrm{mol/min}$; $k_C > 0.332\ \mathrm{s}^{-1}$ for C1.1 at $f_{\mathrm{In}}=57$) and $k_D < 0.120\ \mathrm{s}^{-1}$ for excess-In D1.2 ($f_{\mathrm{In}} = 28, f_{\mathrm{Ga}} = 9\ \mu\mathrm{mol/min}$), i.e., $k_A/k_D > 3.02$. Because the monotonic saturable attachment function obeys $k_A/k_D \le f_{\mathrm{Ga},A}/f_{\mathrm{Ga},D} = 33/9 = 3.67$, this necessary condition is satisfied, but for $k_{\min} = 0$ it requires $K_{\mathrm{Ga}} \ge 103\ \mu\mathrm{mol/min}$---meaning $k_{\mathrm{step}}$ is nearly linear in $f_{\mathrm{Ga}}$ across the experimental range and the saturable functional form is a model assumption rather than required by the data. (For C1.8 and D1.1, both give $k_{\mathrm{crit}} = 0.076\ \mathrm{s}^{-1}$ and cannot be separated.) Illustratively, independently reducing $k_{\mathrm{step}}$ from $1.0$ to $0.075\ \mathrm{s}^{-1}$ lowers the predicted critical TMIn flow from $148$ to $21.9\ \mu\mathrm{mol/min}$ (a sensitivity check rather than an independent quantitative prediction of the Series~D onset).

    Crucially, differentiating the steady-state balance $s_{\mathrm{eff}} f_{\mathrm{In}} = L(\theta) + k_{\mathrm{step}}(f_{\mathrm{Ga}})\theta$ at fixed temperature $T$, effective In supply $s_{\mathrm{eff}} f_{\mathrm{In}}$, and condensation threshold $\theta_c$ (with $f_{\mathrm{Ga}} > 0$, $R_{\mathrm{In}} > 0$, $k_{\mathrm{step}} > 0$, and $L_f = (\partial L/\partial f_{\mathrm{Ga}})_\theta = 0$) yields
    \begin{align}
        0 \le \eta &\equiv \left(\frac{\partial \ln R_{\mathrm{In}}}{\partial \ln f_{\mathrm{Ga}}}\right)_{s_{\mathrm{eff}} f_{\mathrm{In}}, T, \theta_c} \nonumber \\
                   &= \left(\frac{f_{\mathrm{Ga}} k'_{\mathrm{step}}}{k_{\mathrm{step}}}\right) \frac{L'}{L' + k_{\mathrm{step}}} < 1,
    \end{align}
    which is strictly positive when both the attachment coefficient ($k_{\max} > k_{\min} \ge 0, K_{\mathrm{Ga}} > 0$) and the coverage-dependent loss ($L' > 0$) increase with their respective arguments, though its magnitude under our $700\,^\circ\mathrm{C}$ saturated parameters ($k_{\mathrm{step}} = 1.0\ \mathrm{s}^{-1}$) is small ($\eta_{\max} \approx 0.0157$ at $\theta = 0.05\ \mathrm{ML}$ and $0.00068$ at $\theta = 0.25\ \mathrm{ML}$). Consequently, for linear GaN growth ($R_{\mathrm{Ga}} = \mathrm{GR}_{\mathrm{GaN}}/(60\,h_{\mathrm{ML}}) = \gamma_{\mathrm{Ga}} f_{\mathrm{Ga}}/(60\,h_{\mathrm{ML}})$ in $\mathrm{ML/s}$ for $\delta_{\mathrm{GaN}} = 0$, giving $x_{\mathrm{In}} = R_{\mathrm{In}}/(R_{\mathrm{In}} + R_{\mathrm{Ga}})$ where the common conversion factor $60\,h_{\mathrm{ML}}$ cancels),
    \begin{equation}
        \left(\frac{\partial x_{\mathrm{In}}}{\partial \ln f_{\mathrm{Ga}}}\right)_{s_{\mathrm{eff}} f_{\mathrm{In}}, T, \theta_c} = x_{\mathrm{In}}(1-x_{\mathrm{In}})(\eta - 1) < 0.
    \end{equation}
    Similarly, at fixed $f_{\mathrm{Ga}}$, $(\partial R_{\mathrm{In}}/\partial f_{\mathrm{In}})_{f_{\mathrm{Ga}}, T, \theta_c} = k_{\mathrm{step}} s_{\mathrm{eff}}/(J'_{\mathrm{des}} + k_{\mathrm{step}} + J'_{\mathrm{drop}}) > 0$, so the model captures post-onset growth slowdown but may require an additional mechanism (such as droplet-covered area blocking $\varphi$) to explain an actual decrease in $R_{\mathrm{In}}$ with rising $f_{\mathrm{In}}$. Thus, a fixed-$\theta_c$ model accounts for how rising $f_{\mathrm{Ga}}$ at fixed $s_{\mathrm{eff}} f_{\mathrm{In}}$ can enhance $R_{\mathrm{In}}$ and suppress droplets, whereas an actual rise in $x_{\mathrm{In}}$ (as observed at $200\ \mathrm{Torr}$ in Ref.~\cite{Lin2026}) requires explicit Ga-dependent loss reduction ($L_f < 0$, e.g., $\theta_c(f_{\mathrm{Ga}})$ yielding $dR_{\mathrm{In}}/df_{\mathrm{Ga}} = (\theta k'_{\mathrm{step}} L_\theta - k_{\mathrm{step}} L_f)/(L_\theta + k_{\mathrm{step}})$) strong enough to make $\eta > 1$. Because independent data are needed to determine $L_f$ at $100\ \mathrm{kPa}$, we restrict our fixed-$\theta_c$ kinetic claim to potential $R_{\mathrm{In}}$ enhancement and droplet suppression.
    \item \textit{Candidate $\mathrm{GaN(0001)\text{-}3H(T1)}$ reconstruction and droplet condensation}: Surface phase diagrams identify the ECR $\mathrm{GaN(0001)\text{-}3H(T1)}$ reconstruction as a candidate termination under $\mathrm{H_2}$-diluted, higher-temperature MOVPE conditions \cite{Ju2021,Kangawa2026}; whether $\mathrm{3H(T1)}$ persists under the $\mathrm{N_2}$-carrier, $700\text{--}790\,^\circ\mathrm{C}$ In-rich growth conditions of Ref.~\cite{Imura2026} (versus competing $\mathrm{NH}_x$, Ga, and In terminations) requires full grand-canonical evaluation and cannot be inferred from gas-phase $\mathrm{NH_3}$ cracking alone. The clean and $\mathrm{3H(T1)}$ surfaces considered here do not explicitly represent the mixed $\mathrm{NH_3}/\mathrm{NH_2}$ terminations that may occur under MOVPE conditions \cite{Kempisty2023}. On the $\mathrm{3H(T1)}$ model surface, hydridic H atoms ($q_{\mathrm{H}} = -0.321$ to $-0.437\,e$) weaken In binding on the $3/4$ Ga--H sites by $\Delta E_{\mathrm{pass}} = +0.600\ \mathrm{eV}$ ($-1.506 \to -0.906\ \mathrm{eV}$; Table~\ref{tab:surface_dft}), giving a dilute-limit per-site selectivity of $\exp(0.600/k_B T) \approx 903:1$ ($301:1$ total occupancy ratio) at $750\,^\circ\mathrm{C}$. Notably, under the common atomic reference, even the active site ($-1.506\ \mathrm{eV}$) lies $+0.843\ \mathrm{eV}$ above bulk solid metallic In ($-2.349\ \mathrm{eV}$); therefore, the $0.25\ \mathrm{ML}$ active-site density alone does not fix the droplet threshold, which depends on the growth-temperature liquid-In chemical potential, droplet--surface interface energy, and nucleation barrier. Separating $100\ \mathrm{kPa}$ [Fig.~\ref{fig:fig4}(b)] and $200\ \mathrm{Torr}$ CTR [Fig.~\ref{fig:fig4}(c)] regimes shows that once excess In exceeds the condition-dependent $\theta_{\mathrm{In}}^{\mathrm{crit}}$, 3D condensation occurs (metallic In droplets or nitridized 3D InN islands under extreme $\mathrm{NH_3/TEGa} \sim 90000$ \cite{Yamamoto2016}, with $200\ \mathrm{Torr}$ $1005\ \mathrm{K}$ CTR conditions~1 and~3 remaining below $\theta_c$ and conditions~4, 7--9 reaching or exceeding $\theta_c$ \cite{Lin2026}). Notably, the Arrhenius slope of the \textit{in situ} laser-scattering droplet-threshold TMIn partial pressure decreasing from $710$ to $610\,^\circ\mathrm{C}$ ($1.5\times 10^{-2} \to 0.2\times 10^{-2}\ \mathrm{hPa}$ \cite{Yamamoto2016}) yields an effective In re-evaporation barrier of $\sim 1.5\ \mathrm{eV}$, comparable in magnitude to our $\mathrm{3H(T1)}$ active-site binding energy ($1.51\ \mathrm{eV}$), though direct desorption pathway calculations remain needed.
    \item \textit{Low-temperature kinetic limits ($600\text{--}635\,^\circ\mathrm{C}$)}: On bare GaN$(0001)$ ($2\times 2$ cell, bottom two bilayers fixed), Ga adsorption at the three-fold $\mathrm{T4}$ site $(1/3, 1/6)$ induces upward buckling and slight inward lateral displacement of the three coordinated surface Ga atoms ($d_{xy} = 1.828\ \text{\AA}$, $\Delta z = 1.691\ \text{\AA}$ relative to the three bonded Ga atoms, giving $d_{\mathrm{Ga\text{-}Ga}} = 2.490\ \text{\AA}$; $\Delta z = 1.804\ \text{\AA}$ above the 4-atom average top-Ga plane), yielding $E_{\mathrm{ads}}(\mathrm{Ga}) = -3.868\ \mathrm{eV}$ and $E_{\mathrm{ads}}(\mathrm{In}) = -3.383\ \mathrm{eV}$ (Table~\ref{tab:surface_dft}). Because reliable migration barriers require thicker-slab, denser-$k$-mesh, and reconstruction-specific saddle-point calculations (e.g., $\sim 0.4\ \mathrm{eV}$ for Ga on bare GaN$(0001)$ in Ref.~\cite{Zywietz1998}), we do not report diffusion barriers from our 4-bilayer slab. Experimentally, the critical TMIn threshold for droplet condensation drops by an order of magnitude from $710$ to $610\,^\circ\mathrm{C}$ [Fig.~\ref{fig:fig4}(b)] \cite{Yamamoto2016}; reducing TMIn flux below this boundary enables smooth $\mathrm{In}_x\mathrm{Ga}_{1-x}\mathrm{N}$ QWs with $x_{\mathrm{In}} \approx 30\text{--}32\%$ even at $610\text{--}635\,^\circ\mathrm{C}$ \cite{Lin2026,Yamamoto2016}, consistent with kinetic condensation limits rather than spinodal immiscibility at $600\,^\circ\mathrm{C}$ \cite{Imura2026} (though partial strain relaxation cannot be excluded).
    \item \textit{V/III ratio window ($3000\text{--}11000$ vs.\ $\approx 1000$)}: Under the reactor configuration and growth conditions investigated in Ref.~\cite{Imura2026}, nominal V/III ratios of approximately $3000$ or higher were associated with the nitrogen-sufficient growth regime. Applying the clean-reactor first-order $\mathrm{NH_3}$ cracking rate ($\ln k = -11200/T + 6.8446$, $E_a = 0.965\ \mathrm{eV}$ \cite{Ye2019}) gives gas-phase $\alpha_{\mathrm{NH_3}} \approx 0.2\text{--}2.5\%$ for $\tau = 0.2\text{--}1.0\ \mathrm{s}$ across $700\text{--}790\,^\circ\mathrm{C}$---far below the $25\%$ dissociation assumed in bulk equilibrium models \cite{Onabe2019}. The low gas-phase $\mathrm{NH_3}$ cracking fraction may contribute to nitrogen deficiency at low nominal V/III ratios. However, the overlap in the estimated nitrogen supply $\alpha_{\mathrm{NH_3}}\times\mathrm{V/III}$ between $\mathrm{V/III}=1000$ ($2\text{--}25$) and $3000$ ($6\text{--}75$) indicates that gas-phase cracking alone cannot quantitatively explain the observed growth boundary, pointing to surface-catalyzed $\mathrm{NH_3}$ dissociation and deactivation.
    \item \textit{Absolute precursor flows and the nominal V/III ratio}: The nominal V/III ratio $q = f_{\mathrm{NH_3}}/F$ (where $F = f_{\mathrm{Ga}} + f_{\mathrm{In}}$ is the total group-III molar flow and $r = f_{\mathrm{In}}/F$) is a useful empirical descriptor of the growth window, but it does not uniquely specify either the absolute precursor flows or the reactive nitrogen supply at the growth surface. Formalizing the qualitative observation in Sec.~IV.A of Ref.~\cite{Imura2026} that higher group-III flows reduce the relative impact of In desorption---and complementing earlier experimental studies of In incorporation efficiency versus temperature, $\mathrm{H_2}$ partial pressure, and group-III flows using TMGa \cite{Bosi2004} by analytically treating TEGa-based proportional flow scaling at fixed nominal V/III and vapor-phase In ratios---in nitrogen-sufficient, droplet-free linear growth [Eq.~(\ref{eq:imura})] at fixed $r$, $q$, temperature $T$, pressure, and transport conditions, writing $a = \gamma_{\mathrm{In}} r$, $b = \gamma_{\mathrm{Ga}}(1-r)$, $\delta_I = \delta_{\mathrm{InN}}$, and $\delta_G = \delta_{\mathrm{GaN}}$ (with positive component growth rates) yields
    \begin{align}
        x_{\mathrm{In}} &= \frac{aF - \delta_I}{(a+b)F - \delta_I - \delta_G}, \\
        \left(\frac{\partial x_{\mathrm{In}}}{\partial F}\right)_{r, q, T} &= \frac{b\delta_I - a\delta_G}{[(a+b)F - \delta_I - \delta_G]^2}.
    \end{align}
    With our fitted $\delta_G = 0$, $\delta_I > 0$, and $0 < r < 1$, $(\partial x_{\mathrm{In}}/\partial F)_{r,q,T} > 0$: using the rounded Table~\ref{tab:benchmark} parameters at $700\,^\circ\mathrm{C}$ and $100\ \mathrm{kPa}$ ($\gamma_{\mathrm{Ga}} = 0.1222$, $\gamma_{\mathrm{In}} = 0.0269\ \mathrm{nm/\mu mol}$, $\delta_{\mathrm{InN}} = 0.238\ \mathrm{nm/min}$, $\delta_{\mathrm{GaN}} = 0$), scaling all three precursor flows proportionally at fixed $q = 5000$ and $r = 0.60$ increases the linear-model $x_{\mathrm{In}}$ from $11.93\%$ ($F = 25\ \mu\mathrm{mol/min}$, relative desorption $\delta_{\mathrm{InN}}/(\gamma_{\mathrm{In}}f_{\mathrm{In}}) = 58.98\%$) to $18.88\%$ ($F = 50$, $29.49\%$), $20.97\%$ ($F = 75$, $19.66\%$), and $21.97\%$ ($F = 100$, $14.75\%$) [Fig.~\ref{fig:flow_scaling}(a,b)].

    The nonlinear saturated-desorption model also predicts an increase in the incorporated In fraction when all precursor flows are scaled proportionally. Writing $A = s_{\mathrm{eff}} r F$ and $K = k_{\mathrm{step}} K_\theta$, the droplet-free steady state $A = R_{\mathrm{In}} + J_{\max} R_{\mathrm{In}} / (K + R_{\mathrm{In}})$ has $dA/dR_{\mathrm{In}} = 1 + J_{\max} K / (K + R_{\mathrm{In}})^2$. At fixed $T$, pressure, transport conditions, $q$, $r$, $s_{\mathrm{eff}}$, $J_{\max}$, and $K_\theta$ (with Ga dependence entering solely through $k_{\mathrm{step}}(f_{\mathrm{Ga}})$), proportional scaling gives the general relation
    \begin{equation}
        \left(\frac{\partial \ln R_{\mathrm{In}}}{\partial \ln F}\right)_{r, q, T} = \frac{1 + J_{\max}/(K + R_{\mathrm{In}})}{1 + J_{\max} K/(K + R_{\mathrm{In}})^2} + \eta > 1,
    \end{equation}
    where the first term exceeds unity because numerator minus denominator equals $J_{\max} R_{\mathrm{In}} / (K + R_{\mathrm{In}})^2 > 0$ for $J_{\max} > 0, R_{\mathrm{In}} > 0$, and $\eta \ge 0$ (reducing to the fixed-$k_{\mathrm{step}}$ limit when $\eta = 0$). Equivalently, although $J_{\mathrm{des}} = J_{\max} R_{\mathrm{In}}/(K+R_{\mathrm{In}})$ increases toward $J_{\max}$, its share of the effective In supply, $J_{\mathrm{des}}/(R_{\mathrm{In}}+J_{\mathrm{des}}) = J_{\max}/(K+R_{\mathrm{In}}+J_{\max})$, decreases with increasing $R_{\mathrm{In}}$ (from $64.87\%$ at $F=25$ to $19.15\%$ at $100\ \mu\mathrm{mol/min}$). Since the Ga incorporation rate remains proportional to $F$ ($\delta_{\mathrm{GaN}} = 0 \implies \partial \ln R_{\mathrm{Ga}}/\partial \ln F = 1$), $(\partial x_{\mathrm{In}}/\partial \ln F)_{r,q,T} > 0$; for our $700\,^\circ\mathrm{C}$ saturated-desorption parameters ($\eta = 0$), $x_{\mathrm{In}}$ rises from $10.96\%$ ($F = 25$) to $18.08\%$ ($50$), $20.75\%$ ($75$), and $22.08\%$ ($100\ \mu\mathrm{mol/min}$) [Fig.~\ref{fig:flow_scaling}(a)]. Keller \textit{et al.} \cite{Keller1996} reported a strong dependence of In incorporation efficiency on growth rate in atmospheric-pressure MOCVD of InGaN. Our model offers a possible interpretation of this dependence and distinguishes proportional scaling of all precursor flows at fixed V/III and vapor-phase In ratios from an increase in Ga supply alone.

    Increasing Ga flow alone at fixed effective In supply has the opposite effect [Fig.~\ref{fig:flow_scaling}(c)]. In that case, Ga incorporation increases faster in relative terms than In incorporation ($\eta < 1$), lowering the In fraction in the alloy (e.g., doubling $f_{\mathrm{Ga}}$ from $20$ to $40\ \mu\mathrm{mol/min}$ from the same starting point $x_{\mathrm{In}} = 18.88\%$ raises $x_{\mathrm{In}}$ to $21.97\%$ under proportional scaling but lowers it to $10.43\%$ at fixed $f_{\mathrm{In}} = 30\ \mu\mathrm{mol/min}$). Both conditional predictions apply within the droplet-free regime under unchanged transport and surface conditions and do not imply that $\mathrm{NH_3}$ supply is unimportant near the nitrogen-limited boundary.
\end{enumerate}

\begin{figure*}[t]
\centering
\includegraphics[width=0.89\textwidth]{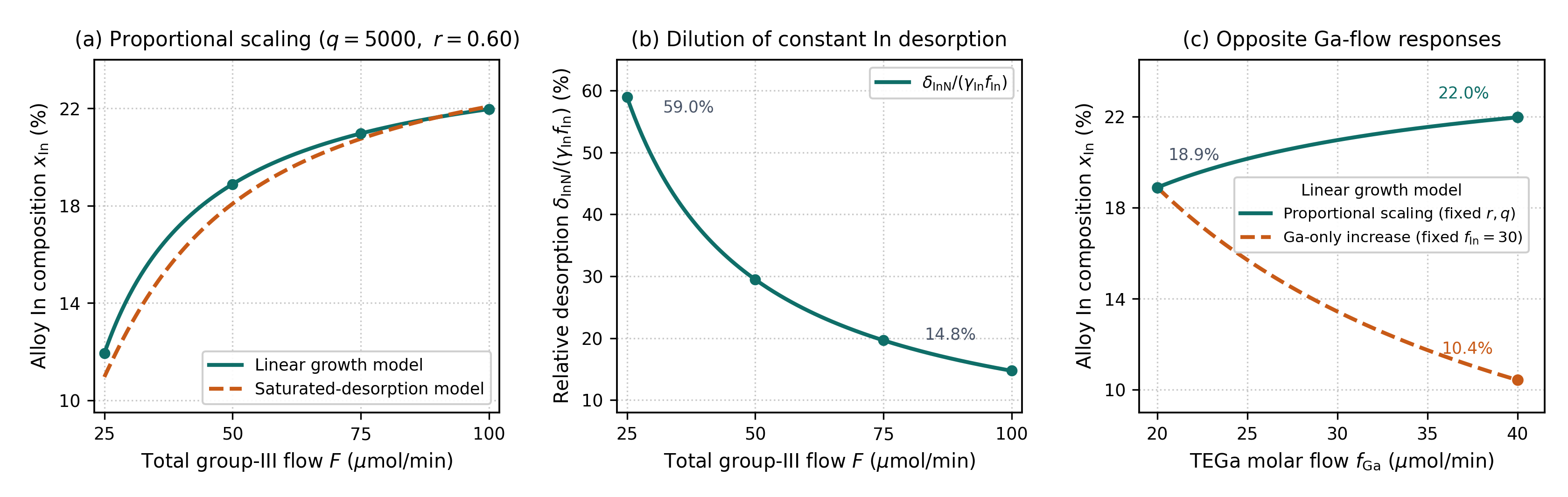}
\caption{\label{fig:flow_scaling}Model-predicted absolute-flow and flow-operation effects on $\mathrm{In}_x\mathrm{Ga}_{1-x}\mathrm{N}$ composition at $700\,^\circ\mathrm{C}$ and $100\ \mathrm{kPa}$ (evaluated using the rounded Table~\ref{tab:benchmark} parameters and the $700\,^\circ\mathrm{C}$ saturated-desorption fit). (a) Alloy In composition $x_{\mathrm{In}}$ versus total group-III flow $F = f_{\mathrm{Ga}} + f_{\mathrm{In}}$ under proportional scaling of all precursors at fixed $q = 5000$ and $r = 0.60$, comparing the linear growth model (solid) and the saturated-desorption model (dashed). (b) Dilution of the relative In desorption fraction $\delta_{\mathrm{InN}}/(\gamma_{\mathrm{In}}f_{\mathrm{In}})$ with increasing $F$ in the linear model. (c) Contrasting the two ways of increasing $f_{\mathrm{Ga}}$ from $20$ to $40\ \mu\mathrm{mol/min}$ (linear model): proportional scaling of all precursors raises $x_{\mathrm{In}}$ ($18.88\% \to 21.97\%$), whereas increasing $f_{\mathrm{Ga}}$ alone at fixed $f_{\mathrm{In}} = 30\ \mu\mathrm{mol/min}$ lowers $x_{\mathrm{In}}$ ($18.88\% \to 10.43\%$).}
\end{figure*}

\section{Multi-Scale Alloy Structure, Phonons, and Coherent Stability}

\begin{table*}[t]
\scriptsize
\setlength{\tabcolsep}{3.0pt}
\caption{\label{tab:sqs}Multi-scale $\mathrm{In}_x\mathrm{Ga}_{1-x}\mathrm{N}$ static mixing enthalpy $\Delta H_{\mathrm{mix}}$ (meV/f.u.) and bimodal bond splitting $\Delta d$ (\AA) from 32- and 72-atom DFT SQS and 256/512-atom MLIP random supercells (512-atom checks at $x = 0.25, 0.50$), together with excess harmonic vibrational free energy $\Delta F_{\mathrm{vib}}(1000\ \mathrm{K})$ (meV/f.u.) evaluated in 72-atom SQS cells.}
\begin{ruledtabular}
\begin{tabular}{lcccccc}
$x_{\mathrm{In}}$ & $\Delta H_{\mathrm{mix}}$ (32-atom) & $\Delta H_{\mathrm{mix}}$ (72-atom) & $\Delta H_{\mathrm{mix}}$ (256-atom) & $\Delta H_{\mathrm{mix}}$ (512-atom) & $\Delta d$ (\AA) & $\Delta F_{\mathrm{vib}}(1000\ \mathrm{K})$ \\
\hline
$0.0625$ & \dots & \dots & $+21.67\pm 0.08$ & \dots & $0.160$ & \dots \\
$0.1250$ & \dots & \dots & $+37.84\pm 1.22$ & \dots & $0.166$ & \dots \\
$0.1875$ & \dots & \dots & $+56.74\pm 2.66$ & \dots & $0.161$ & \dots \\
$0.2500$ & $+91.31$ & $+78.04$ & $+67.30\pm 0.68$ & $+66.24$ & $0.164$ & $-1.32$ \\
$0.5000$ & $+106.21$ & $+92.63$ & $+88.55\pm 3.38$ & $+91.28$ & $0.165$ & $-4.61$ \\
$0.7500$ & $+81.00$ & $+63.69$ & $+62.20\pm 2.09$ & \dots & $0.167$ & $-4.16$ \\
\end{tabular}
\end{ruledtabular}
\end{table*}

\begin{figure*}[t]
\centering
\includegraphics[width=0.98\textwidth]{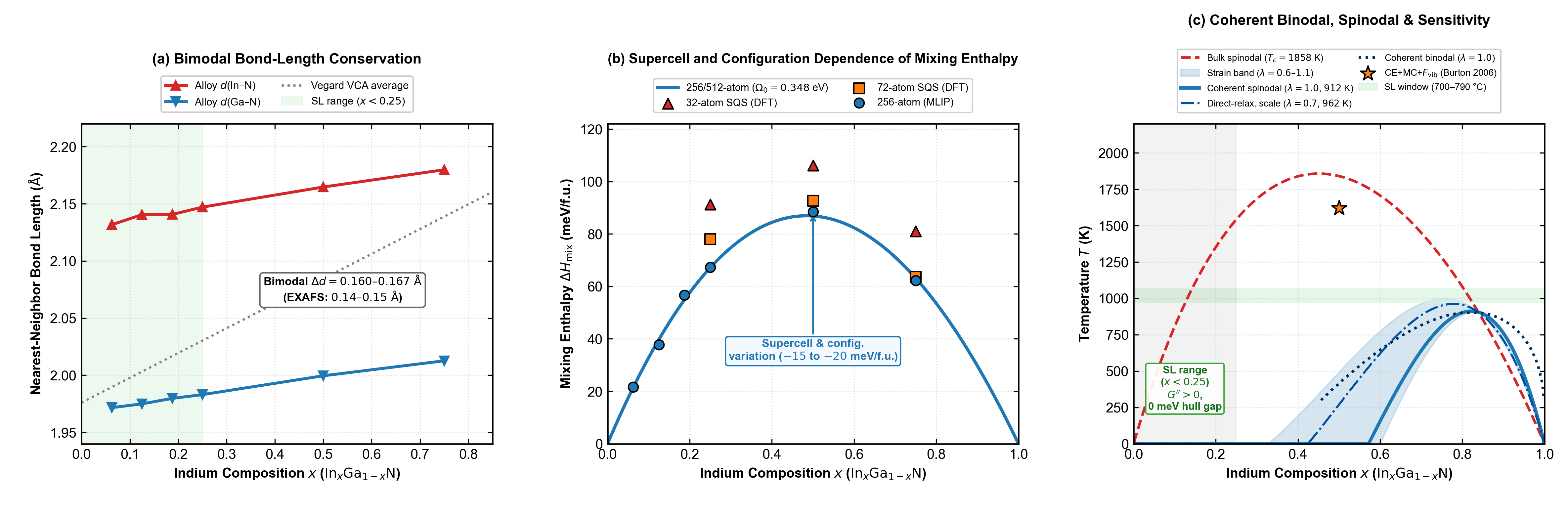}
\caption{\label{fig:fig5}Multi-scale local structure, mixing enthalpy variation, and finite-temperature phase stability of $\mathrm{In}_x\mathrm{Ga}_{1-x}\mathrm{N}$. (a) Bimodal In--N and Ga--N bond lengths across $x = 0.0625\text{--}0.75$ ($\Delta d = 0.160\text{--}0.167\ \text{\AA}$, within $0.01\text{--}0.02\ \text{\AA}$ of EXAFS \cite{Kachkanov2006,Miyanaga2007}). (b) Supercell and configurational variation of asymmetric subregular $\Delta H_{\mathrm{mix}}(x)$ across 32- and 72-atom DFT SQS and 256-atom MLIP random alloys. (c) Finite-temperature phase stability (symmetric vibrational model, $s_0 = 0.1905$) for unstrained bulk ($\lambda = 0$, $T_c = 1858\ \mathrm{K}$, dashed), coherent GaN$(0001)$ epilayers ($\lambda = 1.0$, $T_c = 912\ \mathrm{K}$, solid spinodal and dotted binodal), direct-relaxation strain scale ($\lambda = 0.7$, $T_c = 962\ \mathrm{K}$, dash-dotted), strain sensitivity band ($\lambda = 0.6\text{--}1.1$, shaded), and literature CE+MC+$F_{\mathrm{vib}}$ benchmark (star \cite{Burton2006}).}
\end{figure*}

To establish the structural origin of independent parallel incorporation and rigorously evaluate phase stability without small-cell artifacts, Table~\ref{tab:sqs} and Fig.~\ref{fig:fig5} summarize our multi-scale alloy calculations across 32-, 72-, 256-, and 512-atom supercells:
\begin{enumerate}
    \item \textit{Bimodal bond conservation}: Nearest-neighbor In--N ($2.13\text{--}2.18\ \text{\AA}$) and Ga--N ($1.97\text{--}2.01\ \text{\AA}$) bonds do not average to Vegard virtual-crystal values, preserving a sharp bimodal splitting $\Delta d = 0.160\text{--}0.167\ \text{\AA}$ ($0.142\text{--}0.150\ \text{\AA}$ in 32-atom SQS), within $0.01\text{--}0.02\ \text{\AA}$ of In/Ga $K$-edge EXAFS measurements ($\Delta d \approx 0.14\text{--}0.15\ \text{\AA}$) \cite{Kachkanov2006,Miyanaga2007}. This confirms local tetrahedral bond-length conservation in the alloy (though bimodal bulk bond lengths alone do not prove independent kinetic incorporation).
    \item \textit{Same-cell DFT vs.\ MLIP decomposition, supercell convergence, and vibrational free energy}: $\Delta H_{\mathrm{mix}}(x)$ is asymmetric [Fig.~\ref{fig:fig5}(b)], with $\Omega(0.25) > \Omega(0.75)$ because inserting oversized In into stiff GaN costs more elastic energy than inserting Ga into softer InN. Moving from 32-atom to 72-atom DFT SQS lowers $\Delta H_{\mathrm{mix}}$ by $13\text{--}17\ \mathrm{meV/f.u.}$ to $(\Omega_0, \Omega_1) = (0.3755, +0.0765)\ \mathrm{eV}$ ($T_c^{\mathrm{MF}} = 2355\ \mathrm{K}$), reflecting both supercell relaxation and configurational differences. Our 72-atom \textsc{icet} SQS cells match ideal random pair correlations closely (Warren--Cowley 1NN $\alpha_{\mathrm{1NN}} = +0.0123$ at $x = 0.25, 0.75$ and $0.0000$ at $x = 0.50$; 2NN error $+0.0093$ at $x = 0.25$). To cleanly separate MLIP model error from supercell-size and configurational differences, we evaluated the fine-tuned MLIP on the exact same 72-atom DFT SQS coordinates and end-member references (Supplemental Table~S4): single-point (relaxed) MLIP errors are $-2.78$ ($-2.73$) at $x = 0.25$, $-0.69$ ($-0.49$) at $x = 0.50$, and $-0.70$ ($-0.61\ \mathrm{meV/f.u.}$) at $x = 0.75$. Across five independent random 72-atom MLIP cells, $\Delta H_{\mathrm{mix}}$ averages $68.71 \pm 2.61\ \mathrm{meV/f.u.}$ ($x = 0.25$) and $93.02 \pm 5.85\ \mathrm{meV/f.u.}$ ($x = 0.50$), showing that the single $x = 0.25$ 72-atom SQS ($75.31\ \mathrm{meV/f.u.}$) lies $\sim 2.5\sigma$ above the random 72-atom mean due to higher-order configurational sampling rather than MLIP error. Extending to 256-atom MLIP random alloys (verified against 512-atom supercells within $1\text{--}3\ \mathrm{meV/f.u.}$) yields $(\Omega_0, \Omega_1) = (0.3475, +0.0215)\ \mathrm{eV}$ ($8.01\ \mathrm{kcal/mol}$, static bulk $T_c^{\mathrm{MF}} = 2033\ \mathrm{K}$). Harmonic phonon calculations in 72-atom SQS cells (zero imaginary modes) yield $\Delta F_{\mathrm{vib}}(1000\ \mathrm{K}) = -1.32, -4.61, -4.16\ \mathrm{meV/f.u.}$ at $x = 0.25, 0.50, 0.75$. Unweighted least-squares fitting of $\Delta F_{\mathrm{vib}} = -k_B T s_0 x(1-x)$ gives $s_0 = 0.1905$ (equal-weight $\Omega_{\mathrm{vib}}$ average: $s_0 = 0.1844$), lowering bulk $T_c^{\mathrm{MF+vib}}$ to $1858\ \mathrm{K}$ [Fig.~\ref{fig:fig5}(c)].
    \item \textit{Coherent strain binodal, spinodal, and $\lambda$-scaling sensitivity}: We evaluate the coherent free energy as
    \begin{align}
        G(x,T) &= x(1-x)[\Omega_0 + \Omega_1(1-2x)] \nonumber \\
               &\quad + k_B T[x\ln x + (1-x)\ln(1-x)] \nonumber \\
               &\quad - k_B T s_0 x(1-x) + \lambda M(x)\epsilon(x)^2 V(x),
    \end{align}
    where biaxial moduli $M(x) = (1-x)M_{\mathrm{GaN}} + x M_{\mathrm{InN}}$ ($449.6$ and $262.4\ \mathrm{GPa}$, derived from wurtzite elastic constants \cite{Wright1997}), $a(x) = (1-x)a_{\mathrm{GaN}} + x a_{\mathrm{InN}}$ (MLIP equilibrium $a_{\mathrm{GaN}} = 3.2139\ \text{\AA}$, $a_{\mathrm{InN}} = 3.5922\ \text{\AA}$), $V(x) = (1-x)V_{\mathrm{GaN}} + x V_{\mathrm{InN}}$ ($23.45$ and $32.45\ \text{\AA}^3/\mathrm{f.u.}$), $\epsilon(x) = [a_{\mathrm{GaN}} - a(x)]/a(x)$, and $\lambda$ scales the biaxial strain energy ($\lambda = 0$ unstrained bulk, $\lambda = 1.0$ linear elastic baseline). Direct coherent-constrained 72-atom MLIP relaxations ($a = a_{\mathrm{GaN}}$ fixed, $\sigma_{zz} = 0$) yield $\Delta E_{\mathrm{strain}}^{\mathrm{direct}} = +6.91\ \mathrm{meV/f.u.}$ at $x = 0.111$ ($-36.7\%$ vs.\ linear $+10.91\ \mathrm{meV/f.u.}$) and $+35.67\ \mathrm{meV/f.u.}$ at $x = 0.250$ ($-32.4\%$ vs.\ linear $+52.79\ \mathrm{meV/f.u.}$), corresponding to $\lambda \approx 0.63\text{--}0.68$ on the low-In side (noting that the predicted high-In critical compositions $x_c \approx 0.75\text{--}0.83$ are extrapolations from this low-In calibration). Sweeping $\lambda = 0.6\text{--}1.1$ yields coherent critical temperatures of $998\text{--}907\ \mathrm{K}$ [symmetric $s_0 = 0.1905$, Fig.~\ref{fig:fig5}(c)] \cite{Karpov1998,Teles2000} and $914\text{--}830\ \mathrm{K}$ under asymmetric vibrations ($s_0 = 0.1905, s_1 = -0.1758$; bulk $1929\ \mathrm{K}$). Evaluating the numerical lower convex hull ($\Delta x = 5\times 10^{-4}$, tolerance $10^{-4}\ \mathrm{meV}$) across all $\lambda \in [0.6, 1.1]$ demonstrates that for $x < 0.25$ across $700\text{--}790\,^\circ\mathrm{C}$, $G(x,T)$ remains strictly convex ($\min G'' = +0.554\text{ to }+1.249\ \mathrm{eV}$ symmetric; $+0.510\text{ to }+1.205\ \mathrm{eV}$ asymmetric) with zero convex-hull binodal driving force ($0.0000\ \mathrm{meV}$). This conclusion applies strictly to uniform coherent clamping of thin wurtzite $\mathrm{In}_x\mathrm{Ga}_{1-x}\mathrm{N}$ layers at $x < 0.25$---extending earlier coherency-strain phase-diagram frameworks developed for cubic $(\mathrm{Ga,In})\mathrm{N}$ \cite{Liu2008} to finite-temperature wurtzite alloys with MLIP phonons and $\lambda$-scaling, while remaining distinct from surface-segregation limits \cite{Duff2014}---and does not extend to partially relaxed, morphologically unstable, or high-In films. Stability against compositional phase separation does not imply stability against thermal decomposition involving nitrogen loss \cite{Thaler2010}. For comparison, Yamamoto \textit{et al.} \cite{Yamamoto2015} reported thickness-dependent phase separation in thick InGaN films (about $1\ \mu\mathrm{m}$). Reciprocal space mapping showed full relaxation in a $0.3\ \mu\mathrm{m}$ film with $x = 0.3$ on a GaN/sapphire template.
\end{enumerate}

\section{Nonpolar $m$-Plane and $a$-Plane Surface Energetics}

\begin{figure}[t]
\centering
\includegraphics[width=\columnwidth]{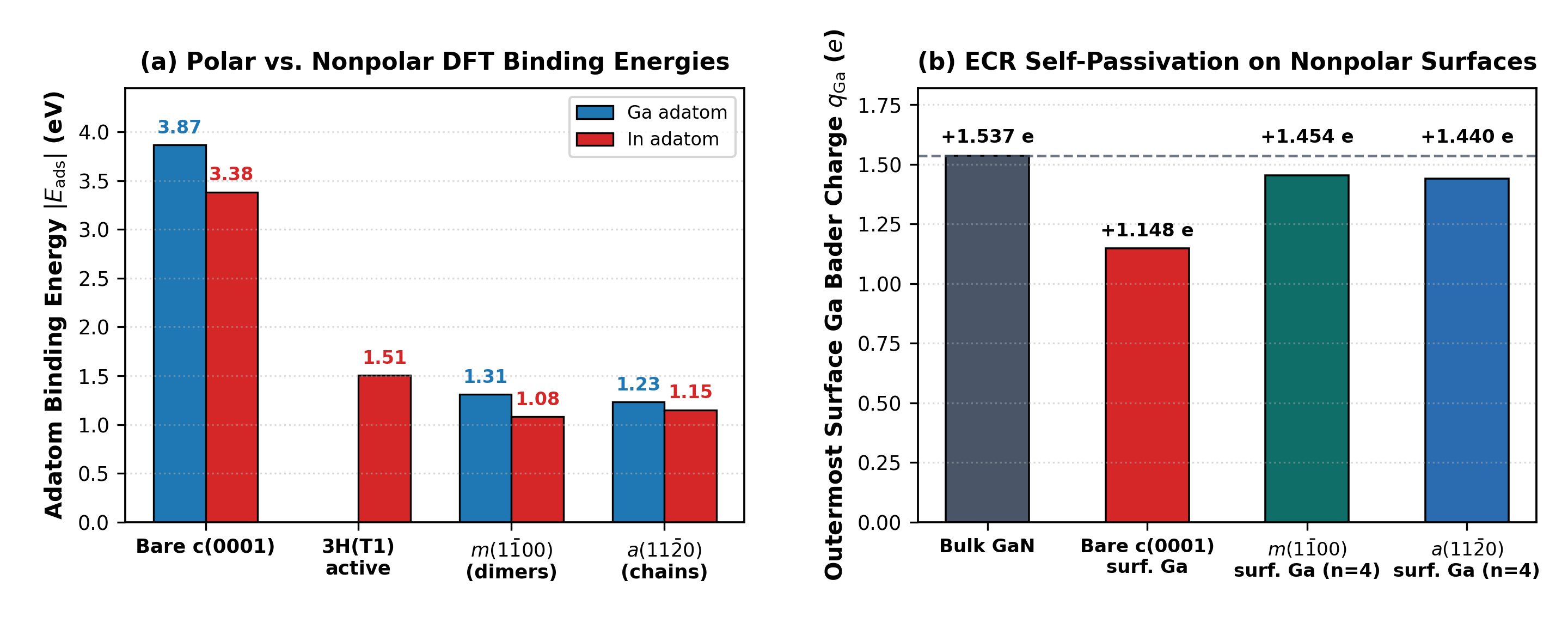}
\caption{\label{fig:fig6}Pure DFT comparison of polar GaN$(0001)$ and nonpolar $m$-plane $(1\bar{1}00)$ and $a$-plane $(11\bar{2}0)$ surfaces ($\gamma_m = 1.602$, $\gamma_a = 1.668\ \mathrm{J/m^2}$; complete numerical summary in Supplemental Table~S5). (a) Ga and In adatom binding energies $|E_{\mathrm{ads}}|$ comparing bare $c$-plane, candidate $\mathrm{3H(T1)}$ active site, $m$-plane Ga--N dimers, and $a$-plane Ga--N zigzag chains. (b) Mean surface Ga Bader charges $q_{\mathrm{Ga}}$ confirming ECR self-passivation on clean nonpolar terminations.}
\end{figure}

As a brief DFT extension beyond $c$-plane $(0001)$ \cite{Farrell2012,Hu2022}, slab relaxations yield nonpolar cleavage energies $\gamma(1\bar{1}00) = 1.602\ \mathrm{J/m^2} < \gamma(11\bar{2}0) = 1.668\ \mathrm{J/m^2}$ (Supplemental Table~S5), matching the relative ordering $\gamma_m < \gamma_a$ of earlier LDA benchmarks \cite{Northrup1996} while differing in absolute values due to the PBE functional. Bader charge analysis highlights the distinct nonpolar surface motifs: whereas bare polar GaN$(0001)$ exhibits under-coordinated metallic surface Ga ($q_{\mathrm{Ga}} = +1.148\,e$), outermost surface Ga atoms on both clean $m$-plane Ga--N dimers ($q_{\mathrm{Ga}} = +1.454\,e$, $n=4$ surface Ga; all 16 slab Ga $+1.454\text{--}+1.540\,e$, mean $+1.504\,e$) and $a$-plane Ga--N zigzag chains ($+1.439\text{--}+1.441\,e$, mean $+1.440\,e$ over $n=4$ surface Ga; all 16 slab Ga $+1.439\text{--}+1.550\,e$, mean $+1.513\,e$) retain near-bulk ionization ($+1.537\,e$), consistent with ECR self-passivation [Fig.~\ref{fig:fig6}(b)]. Consequently, adatom binding weakens relative to bare polar $(0001)$ ($E_{\mathrm{ads}}(\mathrm{Ga}) = -3.868\ \mathrm{eV}$, $E_{\mathrm{ads}}(\mathrm{In}) = -3.383\ \mathrm{eV}$): Ga binding drops to $-1.311\ \mathrm{eV}$ ($m$-plane) and $-1.233\ \mathrm{eV}$ ($a$-plane), while In binding drops to $-1.079\ \mathrm{eV}$ ($m$-plane) and $-1.150\ \mathrm{eV}$ ($a$-plane) [Fig.~\ref{fig:fig6}(a)]. Because the In binding reduction is $2.23\text{--}2.30\ \mathrm{eV}$ relative to bare $(0001)$ but only $0.356\text{--}0.427\ \mathrm{eV}$ relative to the $\mathrm{3H(T1)}$ active site ($-1.506\ \mathrm{eV}$)---and Ga binding weakens simultaneously, consistent with orientation-dependent Ga-coverage models \cite{Hu2022} and comparative MOVPE studies of polar $c$-plane versus nonpolar $m$-plane InGaN quantum wells \cite{Wernicke2012} (without generalizing $m$-plane experimental trends directly to the $a$-plane)---quantitative orientation-dependent growth-rate projections require dedicated nonpolar kinetic and co-loaded experimental studies.

\section{Conclusions}

We have presented a first-principles-informed kinetic and thermodynamic analysis of atmospheric-pressure ($100\ \mathrm{kPa}$) $\mathrm{In}_x\mathrm{Ga}_{1-x}\mathrm{N}$ MOVPE, explicitly separating ab initio energetics from empirically fitted constants and model hypotheses across three core findings:
\begin{enumerate}
    \item \textit{Gas-phase thermochemistry and In-loss constraints}: Under actual reactor partial pressures, TEGa Step~2 $\beta$-elimination is strongly exergonic across $700\text{--}790\,^\circ\mathrm{C}$ and cannot alone explain the $+12\%$ rise in $\gamma_{\mathrm{Ga}}(T)$; Eq.~(3) therefore serves as an empirical parameterization. For TMIn, ideal-gas $\mathrm{2\,In \rightleftharpoons In_2}$ equilibrium ($0.20\text{--}0.78\%$ with DFT, $<0.002\%$ with experimental $D_0^\circ$ \cite{Balducci1998}) or pure bimolecular loss ($R^2_{\mathrm{lin}} = 0.828$) cannot sustain an apparent $78\text{--}90\%$ reduction in relative incorporation efficiency with preserved linearity, favoring an effective first-order loss channel; however, growth-rate linearity alone cannot separate gas-phase from surface first-order loss. Re-evaluated condensed-phase thermochemistry (Sec.~II.B; $\Delta G^\circ = -5.88\text{ to }-5.86\ \mathrm{kcal/mol}$ at $P^\circ = 1\ \mathrm{atm}$) shows that $\mathrm{H_2}$-assisted InN etching is favorable in $\mathrm{H_2}$ carrier gas ($\Delta G \approx -8.3\text{ to }-8.6\ \mathrm{kcal/mol}$) but reverses sign in $\mathrm{N_2}$ ($+5.4\text{ to }+8.6\ \mathrm{kcal/mol}$ at $p_{\mathrm{NH_3}} \approx 0.33\ \mathrm{atm}$).
    \item \textit{Empirical kinetic benchmark, opposite flow operations, and conditional droplet bounds}: Across six model families under a common variance-normalized objective (23 Series~A--C samples), Eqs.~(3)--(5) achieve $R^2(x_{\mathrm{In}}) = 0.967$ ($\mathrm{RMSE} = 1.21\ \mathrm{at.\%}$; LOTO $2.56\%$ interpolated, $5.29\text{--}5.31\%$ extrapolated), while constant-$\delta_{\mathrm{InN}}$ (M5) and purely empirical (M6) 6-parameter fits achieve slightly smaller LOTO extrapolation errors ($4.72\text{--}5.19\%$), and $E_a$ profile scans show weak identifiability across $0.0\text{--}0.7\ \mathrm{eV}$ from three temperatures alone. In the conditional surface-coverage model, increasing $f_{\mathrm{Ga}}$ alone at fixed $s_{\mathrm{eff}} f_{\mathrm{In}}, T, \theta_c$ yields $0 \le \eta < 1$, lowering $x_{\mathrm{In}}$ unless explicit Ga-dependent loss reduction ($L_f < 0$) is sufficiently strong to make $\eta > 1$; conversely, proportional scaling of all precursor flows at fixed nominal V/III and vapor-phase In ratios gives $(\partial\ln R_{\mathrm{In}}/\partial\ln F)_{r,q,T} > 1$ and raises $x_{\mathrm{In}}$ in both linear and droplet-free saturated-desorption models by reducing the relative contribution of In desorption.
    \item \textit{Coherent alloy stability restricted to $x < 0.25$ at $700\text{--}790\,^\circ\mathrm{C}$}: For all three 72-atom SQS cells, absolute errors in MLIP mixing enthalpies relative to DFT were below $3\ \mathrm{meV/f.u.}$ both before and after MLIP relaxation, cleanly separating MLIP model error from configurational variance and cell-size effects. Combining 256/512-atom static alloys and 72-atom harmonic phonons ($s_0 = 0.1905$) across $\lambda = 0.6\text{--}1.1$ extends coherent-strain stability analyses beyond earlier cubic alloy models \cite{Liu2008} to wurtzite $\mathrm{In}_x\mathrm{Ga}_{1-x}\mathrm{N}$, yielding coherent $T_c^{\mathrm{coh+vib}} = 907\text{--}998\ \mathrm{K}$ (symmetric) and $830\text{--}914\ \mathrm{K}$ (asymmetric) and demonstrating strictly convex $G(x,T)$ ($\min G'' > +0.50\ \mathrm{eV}$) and zero binodal driving force specifically under uniform coherent clamping for $x < 0.25$ at $700\text{--}790\,^\circ\mathrm{C}$.
\end{enumerate}

Several open challenges merit dedicated future investigation. Quantitatively describing post-onset growth-rate plateaus in excess-In regimes may require incorporating droplet-covered surface area blocking ($\varphi$) together with droplet re-evaporation mass balance. On the atomistic side, slab-thickness and $k$-mesh convergence checks and climbing-image nudged elastic band (CI-NEB) diffusion/desorption barriers across competing $\mathrm{GaN(0001)}$ terminations, grand-canonical surface phase diagrams under active $\mathrm{N_2}$/In flux, larger $4\times 4$ surface supercells, and direct coherent-constrained alloy relaxations at high In compositions ($x \approx 0.75\text{--}0.85$) will further tighten the kinetic and thermodynamic bounds established here.

\end{document}